\documentclass{article}
\pdfoutput=1
\usepackage{graphicx} 

\usepackage{amsmath, amsfonts, amssymb}
\usepackage{amsthm}
\usepackage[table]{xcolor} 
\usepackage{arydshln}
\usepackage{subfig}
\usepackage{bbm}
\usepackage{braket}

  \usepackage{tikz-cd}
\usepackage{tabularray}

  \definecolor{dark-gray}{gray}{0.20}
  \definecolor{gray}{gray}{0.30}
  \definecolor{light-gray}{gray}{0.80}
  \definecolor{dark-red}{rgb}{0.7,0,0}
  \definecolor{dark-green}{rgb}{0.1,0.4,0}
  \definecolor{dark-blue}{rgb}{0.3,0.3,0.7}
  \definecolor{light-blue}{rgb}{0.8,0.8,1}
      \definecolor{swamp}{RGB}{240, 199, 197}

\usepackage{setspace} 

\newcommand{\be}{\begin{equation}}
\newcommand{\ee}{\end{equation}}

\def\be{\begin{equation}}
\def\ee{\end{equation}}
\def\bea{\begin{eqnarray}}
\def\eea{\end{eqnarray}}

\newcommand{\beq}{\begin{equation}}  \newcommand{\eeq}{\end{equation}}
\newcommand{\bal}{\begin{aligned}}   \newcommand{\eal}{\end{aligned}}
\def\beqa{\begin{eqnarray}}
\def\eeqa{\end{eqnarray}}

\newcommand{\I}{\text{Im}\,}
\newcommand{\C}{\mathbb{C}}
\newcommand{\R}{\mathbb{R}}
\newcommand{\Q}{\mathbb{Q}}
\newcommand{\Z}{\mathbb{Z}}

\newcommand{\Spin}{\mathrm{Spin}}

\newcommand{\RP}{\mathbb{RP}}

\newcommand{\Hom}{\mathrm{Hom}}

\def\simleq{\; \raise0.3ex\hbox{$<$\kern-0.75em
      \raise-1.1ex\hbox{$\sim$}}\; }
   \def\simgeq{\; \raise0.3ex\hbox{$>$\kern-0.75em
      \raise-1.1ex\hbox{$\sim$}}\; }

\numberwithin{equation}{section}

\usepackage{jheppub}
\usepackage{hyperref}

\hypersetup{
	colorlinks=true,
	linkcolor=dark-blue,
	citecolor=dark-red,
	urlcolor=dark-green,
	linktoc=page
}

\theoremstyle{remark}

\title{\centering Modular invariance and Dai-Freed anomalies of Type II asymmetric orbifolds}
\author{Michelangelo Tartaglia}
\affiliation{Instituto de Física Teórica IFT-UAM/CSIC, C/ Nicolás Cabrera 13-15, Campus de Cantoblanco, 28049 Madrid, Spain}
\affiliation{Departamento de Física Teórica, Universidad Autónoma de Madrid,
28049 Cantoblanco, Madrid, Spain}
\emailAdd{michelangelo.tartaglia@estudiante.uam.es}
\abstract{We study the consistency of asymmetric toroidal Type II orbifolds from the perspective of Dai-Freed anomalies, for a generic, possibly non-abelian, finite quotient group $G$. We show that for Type II orbifolds, worldsheet supersymmetry in the parent theory implies that the point group $P_G$ of rotations is always free of pure gauge anomalies. Therefore anomalies of Type II toroidal orbifolds necessarily come from including coordinate shifts in the orbifold action. 
The anomaly theory can be expressed as a Chern-Simons functional on differential cocycles valued in a local coefficient system twisted by the point group $P_G$. This way, we recover conditions that were identified in the literature as sufficient for modular invariance, and show that they are strictly necessary as well. For cyclic groups $G=\Z_N$, we recover that level matching is enough. We also compute the bordism group $\Omega^\Spin_3(BG)$ for some classes of non-abelian groups, giving criteria for when level matching is enough and when additional non-abelian anomalies may arise. As an example, we give a $Q_8$ orbifold for which such an anomaly is invisible in the one-loop partition function, and can only be detected at higher loops.}
\hypersetup{pageanchor=false}
\makeatletter
\let\old@fpheader\@fpheader
\makeatother
\preprint{ {\tt IFT-UAM/CSIC-26-191}\\}
\hypersetup{
    pdftitle={Modular invariance and Dai-Freed anomalies of Type II asymmetric orbifolds},
    pdfauthor={Michelangelo Tartaglia},
    pdfsubject={asymmetric orbifolds}}

\begin{document}

\maketitle

\section{Introduction}

It has been known for a very long time that string theory compactifications make sense not only on smooth manifolds, but also on non-smooth quotients thereof, dubbed orbifolds \cite{Dixon:1985jw,Dixon:1986jc}. By giving up on the sigma model interpretation, one can do something more general by quotienting the worldsheet theory differently in the left and right moving sectors, giving rise to asymmetric orbifolds \cite{Narain:1986qm,Narain:1990mw}. These have often been explored in the literature, for a variety of both formal and more phenomenological purposes, see \cite{Kakushadze:1996hj,Kachru:1998hd,Dabholkar:1998kv,Blumenhagen:1998uf,Shiu:1998he,Blumenhagen:2000fp,Aoki:2003sy,Aoki:2004sm,Bianchi:2008cj,Satoh:2015nlc,Satoh:2016izo,Sugawara:2016lpa,Florakis:2017zep,Gkountoumis:2023fym,Gkountoumis:2024boj,Gkountoumis:2025btc,Baykara:2023plc,Baykara:2024vss,Baykara:2025gcc,Aldazabal:2025zht,Aldazabal:2026hix,Grana:2026cdz,Detraux:2026gjk,Faraggi:2026bhv} for a non-exhaustive survey.

In particular, asymmetric orbifold ``compactifications'' can give rise to spacetime theories with exotic properties that their geometric counterparts do not allow. For example, they have been used to construct theories with exotic supersymmetries both in two \cite{Florakis:2017zep} and four dimensions \cite{Bianchi:2008cj}; supersymmetric theories with no hypermultiplets \cite{Dolivet:2007sz,Baykara:2023plc} or with no massless scalars at all apart from the dilaton, the so-called String Islands \cite{Dabholkar:1998kv,Baykara:2025gcc,Aldazabal:2025zht,Aldazabal:2026hix,DeFreitas:2026mog}; non-supersymmetric tachyon-free theories with unexpected suppression of the vacuum energy \cite{Kachru:1998hd,Satoh:2015nlc,Larotonda:2026hxy}.

To further explore this corner of the Landscape and figure out what other interesting properties might arise there, it is important to understand what the rules for constructing consistent orbifolds are in the first place. Most of the literature focuses on abelian, and often cyclic, orbifolds, since consistency conditions are very well known in that case, and consist of a modified version of level matching \cite{Freed:1987qk}.

In this work, we examine such consistency conditions for asymmetric toroidal Type II orbifolds $T^d/G$ with a generic finite group $G$, focusing mostly on non-abelian $G$, where more structure arises. This is a necessary first step towards the systematic exploration of non-abelian asymmetric orbifolds. 

From the worldsheet CFT point of view, the orbifolding procedure is equivalent to the gauging of a global symmetry $G$ \cite{Dijkgraaf:1989hb,Dijkgraaf:1989pz,Brunner:2013ota,Gaiotto:2014kfa,Bhardwaj:2017xup,Giaccari:2022xgs}. In the symmetric orbifold case, $G$ is usually a discrete subgroup of isometries of the compactification target space. When there are chiral fields in the spectrum, there can be obstructions to gauging a global symmetry, in the form of 't Hooft anomalies. The typical example is chiral fermions: in heterotic string models, there are only left moving fermions with no right moving counterpart, so there can be non-trivial anomalies.
For Type II compactifications, as long as the orbifold action is symmetric between left and right movers, there can be no such anomaly, since the spectrum is not chiral.

If one, however, considers an asymmetric action, the $L$ and $R$ moving degrees of freedom transform differently, so their anomalous phases do not necessarily cancel out. In fact, there are two kinds of possibly anomalous chiral fields: worldsheet fermions $\psi^\mu_{L/R}$, but also the coordinate bosons themselves $X^\mu_{L/R}$.

Starting from the very first works on the subject, some consistency conditions on the possible orbifold action have been identified in the literature \cite{Vafa:1986wx,Freed:1987qk}.

Historically, these obstructions to orbifolding were found in concrete constructions as a failure of modular invariance of the partition function \cite{Freed:1987qk}. At one-loop in string perturbation theory, one studies the partition function of the orbifolded theory $\mathcal{T}/G$ on a torus, which can always be expressed as a sum over twisted sectors

\begin{equation}
    \mathcal{Z}^{\mathcal{T}/G}_{T^2}(\tau,\bar{\tau}) = \frac{1}{|G|}\sum_{\substack{g,h\in G \\ [g,h]=1}}\mathcal{Z}^{\mathcal{T}}_{T^2}[g,h](\tau,\bar{\tau})
\end{equation}
where the two elements $g,h\in G$ commute since they are insertions on the non-trivial cycles of the torus, and so are in the image of a morphism $\phi\in \Hom(\pi_1(T^2),G) \simeq \Hom(\Z^2,G)$.

The modular group $SL(2;\Z)$ acts on this sum both by its natural action on the torus parameter $\tau$ and by mapping different sectors into each other, as shown in \hyperref[fig:modular_twisted_sectors]{Figure 1}. Therefore requiring modular invariance of the orbifolded theory's partition function gives non-trivial restrictions on the allowed actions of $G$.
Most of the traditional literature focuses on cyclic orbifolds for which $G= \Z_N$, as it turns out most of the non-trivial ingredients already appear there.

As we review in detail in \hyperref[sec:level_matching]{Section 2.1}, a basic requirement for a $\Z_N$ orbifold to be modular invariant is that it satisfies a modified version of level matching. In a sector twisted by an element $g$ of order $N$, any pair of left and right moving states must satisfy:
\begin{equation} \label{eq:level_matching_basics}
    N(E_L-E_R) \in \Z 
\end{equation}
It turns out that imposing this for every element $g\in G$ is enough to guarantee consistency of the orbifolded theory for all abelian groups $G$. This was shown for string theory worldsheets already in \cite{Vafa:1986wx,Freed:1987qk}, for general fermionic theories at one-loop in \cite{Grigoletto:2021zyv,Yu:2021kzr}, and was recently derived for a specific kind of heterotic cyclic orbifolds in \cite{Cheng:2026abk} from a point of view similar to that which we adopt in this work.

Choosing $G$ to be non-abelian can give rise to additional violations of modular invariance, visible already at one-loop in this language \cite{Freed:1987qk}. We review this in detail in \hyperref[sec:level_matching]{Section 2.1}. The same reference \cite{Freed:1987qk} however gives sufficient conditions for a toroidal $G$-orbifold to be modular invariant at all loops, in terms of the vanishing of some characteristic classes of the representation $\rho$ describing the action of $G$ on the left and right moving torus coordinates. We review the definition and basic properties of these characteristic classes in \hyperref[app:SWclasses]{Appendix B} and discuss their significance in Type II compactifications in \hyperref[sec:TypeII_anomalies]{Section 3}.

Crucially, the conditions presented in \cite{Freed:1987qk} are argued to be sufficient but not necessary for consistency at all loops. One of the main results of this work is to show that by interpreting them from the modern point of view of anomaly theories, they are indeed necessary. The general argument in \hyperref[sec:gen_mapping_tori]{Section 3.5} and the example of \hyperref[sec:Q8_example]{Section 5} show that explicitly.

As anticipated earlier, we take a more abstract point of view on the orbifolding procedure, following the modern approach of e.g. \cite{Gaiotto:2014kfa,Bhardwaj:2017xup,Garcia-Etxebarria:2018ajm}.

The obstruction to consistently gauging a global symmetry $G$ of a theory $\mathcal{T}$ is given by its 't Hooft anomaly. As reviewed in \hyperref[sec:gauging]{Section 2.2}, for a finite group $G$, gauge anomalies of a $d$-dimensional QFT are described by an invertible Topological Quantum Field Theory (TQFT) in one more dimension, called the Anomaly Theory. That is, the anomalous phases under $G$ are captured by bordism invariants in $d+1$ dimensions\footnote{Here, and in the rest of the paper, we consider finite $G$, so there are no perturbative anomalies, and Spin bordism since we are interested in fermionic theories. In other contexts, one may need to use a different tangential structure. 

To write \eqref{eq:global_anomaly_d} we furthermore assumed that the perturbative gravitational anomaly vanishes. This is guaranteed in Type II worldsheets.}

\begin{equation}\label{eq:global_anomaly_d}
    \mathcal{A} \in \Hom\left( \Omega^\Spin_{d+1}(BG),U(1) \right)
\end{equation}

While this is general, since we are ultimately interested in the 2-dimensional CFTs describing string worldsheets, from now on we specialize to $d=2$.
Because of property \eqref{eq:global_anomaly_d}, if one is able to compute the anomaly theory on a complete set of generators for $\Omega_{3}^\Spin(BG)$ and show it vanishes, then the symmetry is anomaly free, and it is certainly safe to gauge it. We adopt the point of view of \cite{Garcia-Etxebarria:2018ajm} which holds that the converse is also true: if the anomaly theory does not vanish on some 3-dimensional manifold $X$, then the orbifolded 2D theory is inconsistent.

When doing string perturbation theory one may argue that this is too stringent a requirement. After all, at a fixed genus $g$, one could restrict oneself to computing the anomaly theory on mapping tori, i.e. manifolds of the form
\begin{equation}\label{eq:mapping_torus_def}
    \mathcal{M}[\varphi,\Sigma_g] = \frac{\Sigma_g \times [0,1]}{(x,0)\sim (\varphi(x),1)}
\end{equation}
where $\Sigma_g$ is a genus $g$ Riemann surface, and the quotient means that one acts with a modular transformation on $\Sigma_g$ when going around the circle $S^1$.

The anomalies discussed in \cite{Garcia-Etxebarria:2018ajm}, dubbed Dai-Freed anomalies, are a generalization of this process where the topology of the spacetime manifold is allowed to change when going ``around the mapping circle''. This should be the case for quantum gravitational theories, but a priori this is not necessarily so for the worldsheet CFT. 

In modern terms, the argument for the conditions outlined in \cite{Freed:1987qk} to be sufficient but not necessary can be precisely phrased as the fact that the anomalous phase could in principle vanish on all mapping tori even though it does not vanish on all 3-dimensional manifolds. We show in \hyperref[sec:gen_mapping_tori]{Section 3.5} that at least for bosonic theories this is not possible, since mapping tori generate the whole oriented bordism group $\Omega_3^{SO}(BG)$ for all choices of $G$.

For many choices of non-abelian groups $G$, it can be that mapping tori with fiber a torus $\Sigma_1 \simeq T^2$ are not enough to generate the bordism group. What this means is that some theories may have a perfectly well-defined partition function at 1-loop, but may nevertheless be anomalous at higher loops.

For Type II theories, we can make even stronger statements. In \hyperref[sec:TypeII_anomalies]{Section 3} we show that the point group of rotations is always anomaly free, for a generic asymmetric action. This is essentially a consequence of supersymmetry: independently in the $L$ and $R$ sectors, the anomalous phases of bosons $X^\mu_{L/R}$ and fermions $\psi^\mu_{L/R}$ cancel each other out for any finite group action. Since the worldsheet fermions only see the point group $P_G$ (equivalently, they are invisible to coordinate shifts) and $P_G$ is anomaly free, the full anomaly theory of a Type II orbifold is essentially bosonic, meaning it does not depend on any spin structure.
This means that the argument in the previous paragraph applies exactly, and we can explicitly prove that in the presence of an anomaly, the partition function at some genus $g$ is ill-defined.

Furthermore, since the anomaly comes from shift actions $X^\mu \mapsto X^\mu+v^\mu$, we are able to describe the anomaly theory precisely for a generic space group action as a Chern-Simons action built out of differential characters valued in a twisted coefficient system specified by the point group. This language recovers exactly the classical level matching conditions for $\Z_N$ orbifolds, and is straightforwardly extendable to any finite $G$, abelian or not. The anomaly is therefore in principle calculable for any finite group. We do this explicitly in \hyperref[sec:semidirect]{Section 4} for some classes of non-abelian groups where we can prove level matching \eqref{eq:level_matching_basics} is enough to cancel all anomalies, and in \hyperref[sec:Q8_example]{Section 5} for an example with $G=Q_8$, the quaternionic group, where the opposite happens: despite the model being level matched and the 1-loop partition function being well-defined, the theory is anomalous at higher loops.

The rest of the paper is organized as follows: in \hyperref[sec:as_orbifolds]{Section 2} we review the general machinery we need in the rest of the paper, namely asymmetric toroidal orbifolds in Type II, and anomaly theories for discrete groups; in \hyperref[sec:TypeII_anomalies]{Section 3} we focus on the anomalies of general asymmetric orbifolds of Type II string theory, showing that anomalies can only come from shift vectors and computing the anomaly theory explicitly; in \hyperref[sec:semidirect]{Section 4} we collect some results about bordism groups of semidirect products, which provide some sufficient criteria for level matching to be enough for a generic 2D fermionic CFT to be consistent; finally in \hyperref[sec:Q8_example]{Section 5} we provide a concrete example of an anomalous Type II toroidal orbifold whose anomaly cannot be detected at one-loop, before concluding in \hyperref[sec:conclusions]{Section 6}. In \hyperref[app:cohomologies]{Appendix A} and \hyperref[app:SWclasses]{Appendix B} we give more details about the necessary mathematical tools, and in \hyperref[sec:calculations]{Appendix C} we go through the spectral sequence calculations that lead to the results of \hyperref[sec:semidirect]{Section 4}.

\section{Review of asymmetric orbifolds and discrete anomalies}\label{sec:as_orbifolds}

In this Section, we review the essential tools for the study of toroidal orbifolds in Type II string theory, and fix the notation we will use for the rest of the paper. For more details, see \cite{Larotonda:2026hxy} and references therein.

A Type II compactification on $T^d$ is fully specified by a choice of Narain lattice, namely an embedding $\Gamma^{d,d} \hookrightarrow \R^{d,d}$ of an even, self-dual lattice of signature $(d,d)$.

Points in this lattice represent the quantized internal momenta $(p_L,p_R)$, defined in terms of Kaluza-Klein momentum and winding of the internal coordinates. The inner product is defined through the indefinite norm $p_L^2-p_R^2$. The orbifold theory is obtained by taking the quotient with respect to a subgroup $G$ of the automorphisms of the Narain lattice \cite{NARAIN198641}. In particular, we focus on crystalline symmetries, for which each element $g \in G$ can be factorized as
\begin{equation}\label{eq:Gaction}
    g | p_L,p_R \rangle = e^{2 \pi i \left(v_L \cdot p_L - v_R \cdot p_R \right)} | \theta_L \, p_L, \theta_R \, p_R \rangle\,,
\end{equation}
where $\theta_L$ and $\theta_R$ are both lattice automorphisms of $\Gamma^{d,d}$ usually called \textit{twists}. $\theta_L$ acts only on the left-moving sector, while $\theta_R$ acts on the right movers. The additional phase is encoded by a $(d+d)$-dimensional vector $v = (v_L,v_R)$ known as the \textit{shift vector}.
With this in mind, we denote a generic group element as a quadruple
\begin{equation}
    g = (\theta_L, \theta_R,v_L,v_R)
\end{equation}

In the context of toroidal orbifolds, the full group generated by twists and shifts is often called the \textit{space group}, which we denote as $S_G$, while the group generated only by the twists is dubbed the \textit{point group}, which we denote as $P_G$. There is then a normal subgroup generated by pure translations. This will be for us a finite abelian group of translations valued in $\frac{1}{N}\Gamma^{d,d}$ for some integer $N$, with translations in $\Gamma^{d,d}$ being identified with the identity. We denote this group as $T$. Since conjugating a translation by a rotation gives another translation, $T$ is normal in $S_G$, and so the three groups fit in an exact sequence
\begin{equation}
    0 \longrightarrow T \longrightarrow S_G \longrightarrow P_G \longrightarrow 0 
\end{equation}
The sequence may or may not split, depending on the precise action of $P_G$ and $T$. This has some consequences at the level of anomalies, as we will see in \hyperref[sec:semidirect]{Section 4}.

We will add a superscript as $S_G^{L/R}$ or $P_G^{L/R}$ if we want to consider the restriction to left or right movers respectively.

When $\theta_L = \theta_R$ and $v_L = v_R$ for every element in the group $G$, the action is called symmetric, and the resulting model still has an interpretation as a sigma model of strings propagating on the (possibly singular) space $T^d/G$. This is because if the action on the left and right-moving bosons $X_L^\mu$ and $X_R^\mu$ is the same, it descends naturally to a well-defined action on the spacetime embedding coordinates $X^\mu = X_L^\mu + X_R^\mu$.

If $\theta_L \neq \theta_R$ for some element, we lose the geometric interpretation as a sigma model, but the model nonetheless makes sense as a quotient of the worldsheet CFT. 

In this work we consider \textit{crystalline} orbifolds\footnote{Something more generic can be done, in which the twists $\theta_{L/R}$ are not lattice automorphisms on their own, but they combine into an automorphism of the Narain lattice $\Gamma^{d,d}$. These are called quasicrystalline actions. For a detailed recent review and application see \cite{Baykara:2024vss}.}, in which both $P^L_G$ and $P^R_G$ are finite subgroups of $GL(d;\Z)$. We will consider only group actions for which the point group is finite. Therefore, any given element $\theta_{L/R}$ is represented by an integral, and hence real, matrix.

Then its eigenvalues come in complex conjugate pairs of phases $e^{2 \pi i \theta_i^{L/R}}$, and we can represent the element as a \textit{twist vector}
\begin{equation} \label{eq:twist_definition}
\left\{
\begin{aligned}
    \Vec{\theta}^{L/R} &= (\theta^{L/R}_1,...,\theta^{L/R}_{d/2})\, \qquad &\text{for $d$ even}\,,\\
    \Vec{\theta}^{L/R} &= (\theta^{L/R}_1,...,\theta^{L/R}_{(d-1)/2},0)\, \qquad &\text{for $d$ odd}\,.
\end{aligned}
\right.
\end{equation}
To describe cyclic orbifolds, it is often convenient to work with this notation.

\subsection{Level matching and modular invariance} \label{sec:level_matching}

There are consistency conditions on the choices of twist $\theta$ and shift vector $v$. In this work we want to show that they can all be interpreted as anomaly cancellation conditions. This was recently accomplished for a specific class of asymmetric heterotic orbifolds in \cite{Cheng:2026abk}.

Before moving on to the language of global anomalies, let us review the classical statements on this topic.

The first result is that for abelian space groups $S_G$ modular invariance of the orbifolded theory $\mathcal{T}/S_G$ is equivalent to a level matching condition \cite{Narain:1986qm, Freed:1987qk}.

The requirement is that in every sector twisted by an element $g$ of order $N$ the energy levels obey
\begin{equation} \label{eq:levelMatch}
    N (E_L - E_R) \in \Z\,,
\end{equation}
for any pair of left and right-moving states.

Let us derive this, following \cite{Freed:1987qk}. For simplicity consider first a bosonic CFT, so one does not need to worry about the action of modular transformations on spin structures and thus on spinors.

The idea is to apply a modular $T$ transformation $N$ times to the one-loop partition function, which for an order $N$ insertion should give back the same result.

\begin{figure}[!t]
    \centering
    \includegraphics[width=0.95\linewidth]{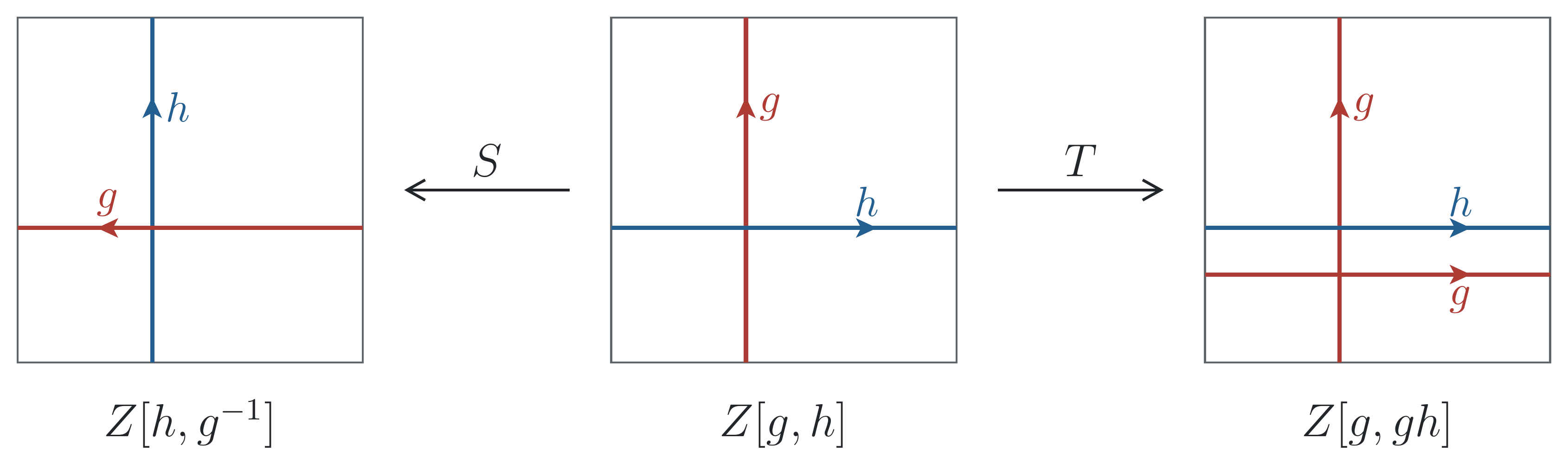}
    \caption{Action of the modular generators $S$ and $T$ on the torus
    sector $\mathcal{Z}[g,h]$ for commuting $g$ and $h$.}
    \label{fig:modular_twisted_sectors}
\end{figure}

In Hamiltonian language, one can see the partition function

\begin{equation}\label{eq:twistedSectorH}
    \mathcal{Z}[g,1] = \text{Tr}_{\mathcal{H}_g} \left( q^{L_0-\frac{c}{24}} \bar{q}^{\tilde{L}_0-\frac{\tilde{c}}{24}} \right)
\end{equation}

in the $g$-twisted sector as an insertion of a $g$-line in the time direction, see e.g. \cite{Bhardwaj:2017xup,Giaccari:2022xgs} for a modern point of view in terms of Topological Defect Lines. For a calculation of the 't Hooft anomaly of a $\Z_N$ symmetry in this language see \cite{Dierigl:2022zll}. We will not need the details of this formalism here. The pictorial idea of \hyperref[fig:modular_twisted_sectors]{Figure 1} is enough. 

A $T$ transformation acts as
\begin{equation}
    \mathcal{Z}[g,1] \mapsto \mathcal{Z}[g,g] = \text{Tr}_{\mathcal{H}_g} \left(  q^{L_0-\frac{c}{24}} \bar{q}^{\tilde{L}_0-\frac{\tilde{c}}{24}}g \right) = \text{Tr}_{\mathcal{H}_g} \left( q^{L_0-\frac{c}{24}} \bar{q}^{\tilde{L}_0-\frac{\tilde{c}}{24}} e^{2 \pi i (L_0-\tilde{L}_0)} \right) 
\end{equation}
where the first expression is written in terms of insertions of $g$, and the second by applying $\tau\mapsto\tau+1$ to \eqref{eq:twistedSectorH}.
For an order $N$ element $g$, applying $T$ $N$ times gives an identity
\begin{equation}
    \mathcal{Z}[g,g^N=1]=\text{Tr}_{\mathcal{H}_g} \left( q^{L_0-\frac{c}{24}} \bar{q}^{\tilde{L}_0-\frac{\tilde{c}}{24}} \right) = \text{Tr}_{\mathcal{H}_g} \left( q^{L_0-\frac{c}{24}} \bar{q}^{\tilde{L}_0-\frac{\tilde{c}}{24}} e^{2 \pi i N (L_0-\tilde{L}_0)} \right)
\end{equation}
For this to hold, the extra phase on the right hand side needs to be trivial on every state, which is precisely the requirement \eqref{eq:levelMatch}.

For a fermionic CFT, one has to be a bit more careful with the action of modular transformations on the torus spin structure \cite{Grigoletto:2021oho}, but the result is analogous.

In Type II, \eqref{eq:levelMatch} translates to a condition on the twist and shift vectors, usually written as \cite{Baykara:2024vss}:
\begin{equation}\label{eq:modInv}
    \sum_i \theta^L_i - \sum_i \theta^R_i  + (v^*_L)^2-(v^*_R)^2 \, \in \, \frac{2\Z}{N} \,,
\end{equation}
where $v^*$ denotes the projection of the vector $v$ onto the subspace on which $\theta$ acts trivially.

In \hyperref[sec:TypeII_anomalies]{Section 3} we will recover this from the point of view of bordism theory, showing that for $N$ odd it is in fact a bit too strong if formulated this way.

For abelian quotients $S_G=A$, imposing this element by element (or equivalently, on each cyclic subgroup $\Z_N \subseteq A$) has been proved to be sufficient to ensure modular invariance at all loops \cite{Freed:1987qk,Grigoletto:2021zyv}.

For non-abelian orbifolds, a subset of the conditions for modular invariance of a $T^d/G$ orbifold is given by imposing it on all abelian subgroups $A \subset G$, or equivalently on the cyclic subgroups generated by each element.

For some non-abelian groups there may be additional global anomalies \cite{Freed:1987qk} not induced by any abelian subgroup. From the worldsheet point of view these arise because in non-abelian orbifolds, states do not quite arrange themselves into sectors twisted by an element $g \in G$, but rather in a whole equivalence class under conjugation, $[g] = \{cgc^{-1} | c \in G\}$.

This can be seen, for example, in the following way: consider a state $\psi$ which is invariant under the action of some element $g$. We can act on $\psi$ with some group element $c$ which does not commute with $g$. What one obtains is not a $g$-invariant state anymore, but rather a state $c\psi$ which is invariant under the conjugate element $cgc^{-1}$.

Concretely, this means that there should be no phase difference in the partition function when considering insertions which are obtained by conjugating with a common element, i.e.
\begin{equation}
    \mathcal{Z}[g,h] = \mathcal{Z}[cgc^{-1},chc^{-1}]\,.
\end{equation}
This phase assignment may not be done in a way that is consistent with modular invariance. In fact one can have triplets $(g,h,c)$ for which a modular transformation sends
\begin{equation} \label{eq:nonAbmodular}
    (g,h) \xrightarrow[]{SL(2;\Z)}(g^ah^b,g^ch^d) = (cgc^{-1},chc^{-1})\,.
\end{equation}
This modular transformation generically gives the partition function a phase, which we then need to impose to be trivial. The phase can be calculated directly when the explicit representation in which all chiral fields transform is known, as explained in \cite{Freed:1987qk}. This, however, requires a case-by-case analysis of all possible problematic sectors.

A sufficient condition to impose to ensure no sector can be problematic was already discussed in \cite{Freed:1987qk}, and it involves two characteristic classes of the representation $\rho$ with which the orbifold group $G$ acts on the coordinate bosons\footnote{The original reference \cite{Freed:1987qk} cares about anomalies of heterotic theories acting symmetrically on the bosons. There the Pontryagin class appears in a slightly different context, since for such an orbifold the anomalous degrees of freedom are the fermions on the supersymmetric side, and the internal $T^{16}$ bosons on the bosonic side. The classes we write here are the natural equivalents in the Type II context. We are also implicitly ignoring shifts for the moment. We will examine their role in the anomaly in a lot of detail later on.} $X^\mu$:
\begin{equation}
    w_2(\rho) \in H^2(BG;\Z_2), \qquad \lambda(\rho):=\frac{1}{2}p_1(\rho)\in H^4(BG;\Z)
\end{equation}
We review the definition of characteristic classes of a representation in \hyperref[app:SWclasses]{Appendix B}. We will discuss the need to impose vanishing of $w_2(\rho)$ at length in \hyperref[sec:TypeII_anomalies]{Section 3}. The important point about the second class $\lambda(\rho)$ is that it can be seen as a bordism invariant.
This is discussed at length in Section 4.2 of \cite{Grigoletto:2021zyv}. The picture is roughly the following.

The Bockstein map associated to the sequence $0\rightarrow \Z \rightarrow \R \rightarrow U(1)\rightarrow0$ gives an isomorphism
\begin{equation}
    H^4(BG;\Z)\simeq H^3(BG;U(1))\simeq \Hom(H_3(BG),U(1))
\end{equation}
This group injects into the group of bordism invariants by pulling back along the forgetful map $\Omega_3^\Spin(BG)\rightarrow H_3(BG)$.

This makes the treatment in terms of anomaly theories the natural way to examine these conditions. We will in fact show that the vanishing of these classes is not only sufficient but rather necessary.

\subsection{Anomaly theories and orbifolding as gauging}\label{sec:gauging}

Orbifolding a worldsheet theory by a $G$ action is equivalent to gauging a subgroup $G$ of the symmetries of the 2D worldsheet CFT \cite{Brunner:2013ota,Gaiotto:2014kfa,Bhardwaj:2017xup,Giaccari:2022xgs}. 

From this point of view, it is then clear that the obstruction to gauging is precisely given by the presence of a 't Hooft anomaly of the symmetry $G$. In the modern understanding, anomalies of a $d$-dimensional theory are described by a Topological Quantum Field Theory in $d+1$ dimensions, the anomaly theory $\mathcal{A}$. Its value on any manifold is usually computed in terms of bordism invariants \cite{Garcia-Etxebarria:2018ajm,Witten:2019bou}.

For 2-dimensional fermionic CFTs such as those of Type II string theories, the possible anomalies $\mathcal{A}$ of a group-like symmetry $G$\footnote{For the only time in this work, here $G$ can be an infinite, or even continuous group.} fit into a short exact sequence
\begin{equation} \label{eq:anomalysequence}
    0 \longrightarrow \Hom\left(\text{Tors}(\Omega_3^\Spin(BG)),U(1)\right)\longrightarrow \mathcal{A} \longrightarrow \Hom\left(\text{Free(}\Omega_4^\Spin(BG)),\Z\right) \longrightarrow 0
\end{equation}
The two outer terms have a clear physical interpretation.

The third term in the sequence, dual to the free part of $\Omega_4^\Spin(BG)$, represents perturbative anomalies. The morphisms giving the bordism invariants can be represented by integration of the anomaly polynomial $I_4$. In dimension 2, there are no mixed gauge-gravitational anomalies. This is reflected by the fact that the anomaly polynomial always splits into a purely gravitational summand, proportional to the first Pontryagin class $p_1(R)$, and a purely gauge anomaly expressed in terms of Chern classes $c_1(F)$ and $c_2(F)$. 
We will see this explicitly for the field content of a toroidal compactification of Type II.

The first term in the sequence represents global anomalies. When the perturbative anomaly cancels, it is well known that the remaining global anomaly is a bordism invariant of $\Omega^\Spin_3(BG)$.
For a finite group $G$, the perturbative part is purely gravitational and reduced bordism groups are purely torsional, so the gauge anomalies we are interested in are classified by
\begin{equation}\label{eq:finiteGanomaly}
    \mathcal{A}|_{G \text{ finite}} \simeq \Hom\left( \Omega^\Spin_3(BG),U(1) \right)
\end{equation}

Working with Type II theories, we are only interested in some particular elements in the group \eqref{eq:finiteGanomaly}. Let us describe them in general.

For the rest of this Section, when we talk about a chiral field, without loss of generality we assume it is a left moving degree of freedom. Right movers behave exactly in the same way but with the opposite chirality, corresponding to an overall minus sign in front of every formula.

The anomaly of a chiral fermion living on a space $X$ and transforming in a complex linear representation $\rho$ of $G$ is captured by the $\eta$-invariant of the Dirac operator coupled to the representation $\rho$. This is defined as a regularized sum over the eigenvalues of the associated Dirac operator:
\begin{equation} \label{eq:bare_eta}
    \eta(\rho,X) = \eta(\mathcal{D}_\rho) = \lim_{s\rightarrow 0} \sum_{\lambda \neq0} \frac{\text{sign}(\lambda)}{|\lambda|^s} \,.
\end{equation}
This is not yet a bordism invariant in dimension 3, because of the aforementioned pure gravitational anomaly. Since the gravitational anomaly is independent of the gauge representation, to turn \eqref{eq:bare_eta} into a bordism invariant, one subtracts from it another $\eta$-invariant coupled to a trivial $G$-representation of the same dimension as $\rho$. More generally, it is convenient to define what is called a virtual representation of $G$.
This is a formal direct sum of $G$-representations
\begin{equation}\label{eq:virtual_reps}
    \rho_\text{virt} = \bigoplus_\alpha n_\alpha \rho_\alpha
\end{equation}
where the coefficients $n_\alpha \in \Z$ are allowed to be negative. Since \eqref{eq:bare_eta} is linear under direct sums, it makes sense to assign it a value on these virtual representations. When the total dimension
\begin{equation}
    \text{dim}(\rho_\text{virt}) = \sum_{\alpha}n_\alpha \text{dim}(\rho_\alpha)
\end{equation}
vanishes, then $\eta(\rho_\text{virt})$, taken modulo integers, is a bordism invariant in \eqref{eq:finiteGanomaly}.

Physically \eqref{eq:virtual_reps} can be seen as a collection of left moving degrees of freedom, those with $n_{\alpha}>0$, plus right moving degrees of freedom with $n_\alpha<0$. When the total dimension vanishes, then $\eta(\rho_\text{virt})$ precisely represents the total gauge anomaly of the system.

Going back to a single chiral fermion transforming in $\rho$, its pure gauge anomaly is given by the reduced $\eta$-invariant:
\begin{equation}
    \mathcal{A}^F[\rho]= \widetilde{\eta}(\rho):= \eta(\rho - \textbf{1}^{\oplus \text{dim}(\rho)}) = \eta(\rho)-\text{dim}(\rho) \eta(\textbf{1})
\end{equation}

Fermions in a Type II worldsheet are only charged under local isometries of the target space, or equivalently only under the point group $P_G$. Therefore what we just discussed is enough to fully describe their anomalies.

The other potentially anomalous fields in Type II compactifications are the chiral coordinate bosons $X_{L/R}^i$. In the usual geometric orbifolds, quotienting by an isometry of the sigma model target space is always a symmetric action, so any anomalous phase would cancel between left and right movers. Since we want to consider a general asymmetric quotient, we have to carefully consider the anomalies of each of the two sectors.

These bosons are not only charged under the point group $P_G$, but rather they see the whole of the space group $S_G$ since the translations $T$ naturally act on them as coordinate shifts
\begin{equation}
    T: X^i_{L/R} \longmapsto X^i_{L/R} + v^i_{L/R}
\end{equation}
We will describe the action of these shift symmetries in detail in \hyperref[sec:TypeII_anomalies]{Section 3}, where we relate the corresponding anomalies to level matching conditions. To describe them precisely one needs to introduce differential cohomology, which we will do in \hyperref[sec:pureshift]{Section 3.2} where it is strictly needed.

For now let us limit ourselves to stating the result for anomalies under transformations in $P_G$. The action on bosons is given by an orthogonal representation $\rho_B:P_G\rightarrow SO(d)$. The anomaly of a chiral boson transforming in a real, linear representation $\rho_B$ is then given as
\begin{equation}
    \mathcal{A}^B[\rho_B] = -\frac{1}{2}\eta(\rho_B^\C)
\end{equation}
Here $\rho_B^\C$ is the complexification of the real representation $\rho_B$, and the factor $\frac{1}{2}$ in front is intuitively to balance out the doubling of the dimension we introduced by complexifying\footnote{This is not specific to bosons. If we had a fermion transforming in a real representation, the same procedure of complexifying and dividing by 2 holds.}. The minus sign in front is crucial: chiral fermions and bosons of the same chirality transforming in the same representation of $P_G$ will contribute opposite anomalous phases\footnote{The idea behind the minus sign is that a fermionic partition function is roughly $$\mathcal{Z}_F \sim \sqrt{\text{Det}(i \mathcal{D})} \,,$$ while a chiral boson can be written as $$\mathcal{Z}_B \sim \frac{1}{\sqrt{\text{Det}(i\mathcal{D})}}\,,$$ for an appropriately defined Dirac-like operator. Their respective anomalous phases are then conjugate to each other. See e.g.~\cite{Monnier:2011mv,Monnier:2013kna} for the precise definition of the bundles which $\mathcal{Z}_{F/B}$ are sections of, and the formal proof of these statements.}. In the specific case of Type II theories, which we ultimately care about, we will explicitly derive the relative minus sign with a perturbative calculation in \hyperref[sec:pointgroupTII]{Section 3.1}, but this holds generally, and it is at the heart of the cancellation for the point group anomalies.

For some groups $G$, we also know the generators of $\Omega_3^\Spin(BG)$. In many examples we encounter, the generators can be found as spherical space forms. These are quotients of the three-sphere $S^3$ obtained analogously to lens spaces. Any finite subgroup $\Gamma$ of $SU(2)$ acts freely on the three sphere since $S^3\simeq SU(2)$. Then one can build a smooth quotient
\begin{equation}
    X_\Gamma \simeq S^3/\Gamma
\end{equation}
These are useful to us because $\eta$-invariants can be computed explicitly on them.
Concretely, given a faithful representation $\rho:G\rightarrow SU(2)$ we can quotient by its image in $SU(2)$ and obtain a manifold
\begin{equation}\label{eq:sphericalspace}
    X_\rho := S^3/\rho(G)\,.
\end{equation}
For these spaces, a concrete formula to compute $\eta$-invariants is known, see e.g. \cite{Gilkey_book,Garcia-Etxebarria:2018ajm}. 
The $\eta$-invariant of a fermion transforming in the complex representation $\rho_F$ on a spherical space form, defined as \eqref{eq:sphericalspace} by a representation $\rho_\text{space}$, is given by
\begin{equation} \label{eq:etaInvariants}
    \eta(\rho_F,X_{\rho_\text{space}}) = \frac{1}{|G|} \sum_{g\neq 1} \frac{\text{Tr}(\rho_F(g))}{\text{Det}(\rho_\text{space}(g)-\mathbb{I}_2)}\,,
\end{equation}
where $\mathbb{I}_2$ is the identity matrix in two dimensions.

In particular, we will often specialize to lens spaces, for which \eqref{eq:etaInvariants} can be made even more explicit.
Let $G=\Z_N$, and consider the usual lens space $L^3_N$ obtained by restricting the diagonal $\Z_N$ action $z_i \mapsto e^{2\pi i/N}z_i$ on $\C^2$. Then a fermion of $\Z_N$ charge $q$ has $\eta$-invariant 
\begin{equation}
    \eta(q,L_N^3) = -\frac{N^2-1-6qN+6q^2}{12N}
\end{equation}
and reduced $\eta$-invariant
\begin{equation}
    \widetilde{\eta}(q,L_N^3) = \eta(q,L_N^3)-\eta(0,L_N^3) =\frac{q(N-q)}{2N}
\end{equation}

We conclude the Section with a comment: the sequence \eqref{eq:anomalysequence} splits but not canonically, giving rise to interesting phenomena captured by ``anomaly interplay'' \cite{Davighi:2022icj}. Since we are content with computing the anomaly of some specific theories instead of the full structure of \eqref{eq:finiteGanomaly}, we will not need this language, but let us remark here that the calculation of \hyperref[sec:pointgroupTII]{Section 3.1} is an application of the logic of anomaly interplay, similarly to the examples of \cite{Davighi:2020uab}.

\section{Anomalies of general Type II orbifolds} \label{sec:TypeII_anomalies}

In this Section we want to specialize the above discussion to the concrete spectrum of a Type II theory. For these theories there is another subtlety, related to the GSO projection. Any orbifolding procedure has to be done compatibly with the GSO projection. Imposing the GSO projection is equivalent to gauging a specific $\Z_2$ symmetry acting on spacetime fermions. Therefore when gauging a properly GSO projected worldsheet by an internal symmetry $G$, one should rather think that we are gauging a bigger group
\begin{equation} \label{eq:GtimesZ2}
    G \times \Z_2^\text{GSO}
\end{equation}
Then the compatibility of gauging $G$ with the GSO projection can be precisely stated as the vanishing of possible mixed 't Hooft anomalies between the two factors in \eqref{eq:GtimesZ2}.

In bordism language, these mixed anomalies are dual to the last summand in 
\begin{equation}\label{eq:GZ2bord}
    \Omega_3^\Spin(BG \times B\Z_2^\text{GSO}) \simeq \Omega_3^\Spin(BG) \oplus \Omega^\Spin_3(B\Z_2^\text{GSO}) \oplus \Omega^\Spin_3(BG \wedge B\Z_2^\text{GSO})
\end{equation}

This anomaly was recently examined in great detail in \cite{Delgado:2026qvy} for general smooth target spaces, and for symmetric orbifolds. There it was shown that for a general orbifold target space $X/G$ the condition for the vanishing of the mixed anomaly can be formulated in terms of equivariant cohomology.
In particular, two equivariant characteristic classes need to vanish:
\begin{equation} \label{eq:equivariantW}
    w_1^G(X) = w_2^G(X)= 0
\end{equation}
These are the equivariant generalizations of the first and second Stiefel-Whitney classes. For a smooth target space manifold $X$, demanding $w_1(X)=0$ and $w_2(X)=0$ is equivalent to demanding $X$ is respectively orientable and spin.

For a toroidal orbifold, the interpretation is also particularly clear, as remarked already in \cite{Delgado:2026qvy} and \cite{Fraiman:2026irf}. A linear isometry of flat space $\R^d$ is an element of $O(d)$. Therefore, the most general (symmetric) $G$ action is given by a representation $\rho^O:G\rightarrow O(d)$. Condition \eqref{eq:equivariantW} can then be rephrased in terms of characteristic classes of this representation:
\begin{equation}
    w_1(\rho) = w_2(\rho)=0
\end{equation}
We review the definitions of characteristic classes of linear representations in \hyperref[app:SWclasses]{Appendix B}, together with proofs of the following statements. For now it suffices to say that the analogy with characteristic classes of the tangent bundle of $X$ holds: $w_1(\rho)$ is the obstruction to lifting the representation to $\rho^{SO}:G\rightarrow SO(d)$, while $w_2(\rho)$ is the obstruction to lifting an orientable representation to a spin representation $\rho^F:G\rightarrow \Spin(d)$. By lifting what we mean is that the three representations fit in the following commutative diagram:
\begin{equation} \label{eq:lifting}
\begin{tikzcd}[column sep=4.8em, row sep=2.3em]
  & \mathrm{Spin}(d) \arrow[d] \\
  & \mathrm{SO}(d) \arrow[d] \\
  G \arrow[r, "\rho^{\mathrm{O}}" {pos=0.65, anchor=south east}]
    \arrow[ur, "\rho^{\mathrm{SO}}" {pos=0.65, anchor=south east, inner sep=1pt, yshift=-5pt}]
    \arrow[uur, "\rho^{\mathrm{F}}" {pos=0.65, anchor=south east, inner sep=1pt, yshift=-5pt}]
  & \mathrm{O}(d)
\end{tikzcd}
\end{equation}

We can also give another equivalent characterization. Let $G_B$ be the finite group acting on the spacetime bosons of the theory, with a representation $\rho_B$. Then the action on spacetime fermions is a priori a representation $\rho_F$ of a finite group $G_F$ defined by a central extension
\begin{equation}
    0 \longrightarrow \Z_2 \longrightarrow G_F \longrightarrow G_B \longrightarrow 0
\end{equation}
The second Stiefel-Whitney class of $\rho_B$ is the obstruction to this extension being split. As we show in \hyperref[app:SWclasses]{Appendix B}, one has
\begin{equation}
    w_2(\rho_B) = 0 \Longleftrightarrow G_F = G_B \times \Z_2
\end{equation}
In agreement with the above, $\rho_F$ then descends to a representation of $G_B$ by restricting its action to the $G_B$ factor inside $G_B\times \Z_2$.

Let us now connect this to the level matching condition as expressed in \eqref{eq:modInv}.

To this end, we restrict to a cyclic group $G = \Z_N$, and consider a generic real representation $\rho$. The condition $w_1(\rho)=0$ just implies that the image of $\rho$ is in $SO(d)$. So the most generic representation is (conjugate to) a direct sum of 2-dimensional blocks
\begin{equation}
    \chi_j = \begin{pmatrix}
            e^{2 \pi i \frac{j}{N}} & 0 \\
            0 & e^{-2 \pi i \frac{j}{N}}
            \end{pmatrix}
\end{equation}
where $j$ runs from $0$ to $N-1$. To compute the second Stiefel-Whitney class of this representation we distinguish the cases where $N$ is odd or even.
For $N$ odd
\begin{equation}
    H^2(B\Z_N;\Z_2) = 0, \qquad N \text{ odd}
\end{equation}
so $w_2(\chi_j)=0$ for all $j$.
For $N$ even we use that for any real rank-2 bundle $L_\R$ underlying a complex line bundle $L$ one has
\begin{equation}
    w_2(L_\R) = c_1(L) \qquad \text{ mod 2}
\end{equation}
and that a complex line bundle over the infinite-dimensional lens space $B\Z_N$ with holonomy $\chi_j$ has $c_1 = j\,x$ with $x$ the generator of
\begin{equation}
    H^2(B\Z_N;\Z) = \Z_N.
\end{equation}
Then we conclude
\begin{equation}
    w_2(\chi_j) = \begin{cases}
        0 \quad &\text{for $N$ odd}\\
        j \, \, \, \text{mod 2} &\text{for $N$ even}
    \end{cases}
\end{equation}
and for a generic $SO(d)$ representation $\rho = \bigoplus_a \chi_{j_a}$
\begin{equation}
    w_2(\rho) = \begin{cases}
        0 \quad &\text{for $N$ odd}\\
        \sum_a j_a \, \, \, \text{mod 2} &\text{for $N$ even}
    \end{cases}
\end{equation}
In terms of the twist vector defined in \eqref{eq:twist_definition} we identify $\theta_i = j_i/N$, so the condition translates to
\begin{equation}
    w_2(\rho)=0 \quad \Longleftrightarrow \quad \begin{cases}
        N \text{ is odd,}\quad \text{or}\\
        \sum_i N\theta_i = \text{0 mod 2 if $N$ is even}
    \end{cases}
\end{equation}
which is precisely the level matching condition \eqref{eq:modInv} for an element without shifts.
This all holds for a generic $SO(d)$ action. To give it more of a physical interpretation, let us specialize to $d=8$, since in light cone quantization the transverse degrees of freedom transform under $SO(8)$. The action on spacetime fermions is specified by lifting $\rho$ to a $\Spin(8)$ representation.

The eigenvalues $\phi_i$ of this lift can be obtained by triality (\cite{cartan1925principe,Baez:2001dm}, see also e.g. \cite{Sen:1995ff,Larotonda:2026hxy} for string theory applications of this) as
\begin{equation}\label{eq:spinlift}
    (\phi_1,\phi_2,\phi_3,\phi_4)^T = \frac{1}{2} \left(
        \begin{array}{cccc}
         1 & 1 & 1 & -1 \\
         1 & 1 & -1 & 1 \\
         1 & -1 & 1 & 1 \\
         -1 & 1 & 1 & 1 \\
        \end{array}
        \right) (\theta_1,\theta_2,\theta_3,\theta_4)^T
\end{equation}
From this it is straightforward to check that imposing $\sum_i\theta_i \in \frac{2 \Z}{N}$ is equivalent to requiring that the order of the action on spinors is also $N$, while if the condition is violated the order of the spinorial action is $2N$. For even $N$ this corresponds to a non-split extension
\begin{equation}
    0 \longrightarrow \Z_2 \longrightarrow \Z_{2N} \longrightarrow \Z_N \longrightarrow 0
\end{equation}
which would represent an actual anomaly $w_2(\rho)\neq 0$, and thus an inconsistent orbifold quotient. For odd $N$ we have that $\Z_{2N}\simeq \Z_2 \times \Z_N$, so the doubling of the order does not signal any anomaly, it simply means that there is an element in the orbifold group which acts purely on fermions, as $(-1)^F$. This necessarily breaks all spacetime SUSY for a symmetric action, but it does not lead to any inconsistency. In fact, one could view $\rho$ as a $\Z_{2N}$ representation and worry if $w_2(\rho)=0$ as an element of $H^2(\Z_{2N};\Z_2)\simeq \Z_2$, but this can never be an issue since characteristic classes are natural under pullbacks, so pulling back $0 \in H^2(\Z_N;\Z_2)$ under the projection $\Z_{2N} \rightarrow \Z_{N}$ can only give 0 again.

Notice that we have not mentioned asymmetric actions yet. The extension to the asymmetric case is in fact straightforward for crystalline actions. The GSO projection is a sum over independent spin structures for the left and right movers, so the argument of \cite{Delgado:2026qvy} applies separately on the left and on the right, see also \cite{Kawahira:2026xom}.
One concludes that the condition for an asymmetric action specified by $\rho_L\neq\rho_R$ is that
\begin{equation}
    w_2(\rho_L)= 0 = w_2(\rho_R)
\end{equation}
From the point of view of needing to extend $\rho$ to a $G$-representation on the fermions, doing it both for the R-NS and NS-R sectors gives the same result.

What we found so far is that for cyclic point groups $\Z_N$, and by extension for any abelian point group $P_G$, the level matching condition for Type II worldsheets is not a pure $P_G$-anomaly cancellation condition, but rather is the condition for compatibility with the GSO projection. 

As we are about to show, this is completely general: in fact SUSY in the Type II parent theory prevents any pure point group anomaly in any toroidal orbifold.

\subsection{Purely rotational action} \label{sec:pointgroupTII}

In this Section, we want to prove that a general Type II orbifold can have no pure point group anomalies. What we mean is the following. Consider a toroidal compactification of Type II string theory, in light cone gauge, and quotient it by a purely rotational action $G = P_G$. Equivalently, no group element contains shifts. At the beginning of this Section we considered mixed anomalies with the GSO projection, connecting the main result of \cite{Delgado:2026qvy} with the classical level matching conditions.

Now we want to examine the pure gauge anomalies, which as described in \hyperref[sec:gauging]{Section 2.2} are dual to 
\begin{equation}
    \Omega_3^\Spin(BG)
\end{equation}
The idea is that to compute the corresponding $\eta$-invariant for generic $G$ and $\rho$, we want to view the anomaly as a pullback of a local anomaly of $\Spin(8)$.

We use $\Spin(8)$ because in light-cone quantization this is the symmetry group which the non-light-cone coordinates transform under. This therefore describes the most general toroidal orbifold. Specializing to a quotient of some $T^d$ with $d<8$ amounts to restricting to a subgroup $\Spin(d)\subset \Spin(8)$, so everything we say in this Section applies just the same.

More precisely, the representation $\rho:G\rightarrow SO(8)$ in which worldsheet bosons and fermions (which are spacetime bosons) transform maps $G$ into a subrepresentation of the fundamental $8_v$ representation of $\Spin(8)$. When considering an asymmetric action, $\rho$ similarly describes a map from $G$ to $\Spin(8)_L \times \Spin(8)_R$. We use $\Spin(8)$ instead of $SO(8)$ because, as argued extensively earlier in this Section, compatibility with the GSO projection implies that the action of $G$ on spacetime fermions must be well defined.

We can then use that \cite{Garcia-Etxebarria:2018ajm}
\begin{equation} \label{eq:bordSpin8}
    \Omega^\Spin_3(B \Spin(8)) = 0
\end{equation}
to extend a $G$-bundle on any 3-manifold $X$, where we want to compute the anomaly theory, to a bounding 4-manifold $Y$ equipped with a $\Spin(8)$-bundle that restricts on the boundary $\partial Y = X$ to have only $G\subset \Spin(8)$ holonomies.

Furthermore, by using \eqref{eq:bordSpin8} in \eqref{eq:anomalysequence} we see that all $\Spin(8)$ anomalies can be detected by a local anomaly polynomial calculation.

Considering asymmetric actions, one also has\footnote{The reason why \eqref{eq:bordSpin8} is trivial is that group homology is also trivial in low degree: $H_p(B\Spin(8);A)=0, \,\, p =1,2,3$ for both $A=\Z$ and $A=\Z_2$. This, together with $\Omega^\Spin_3(pt)=0$, implies that the second page $E^2_{p,q}$ of AHSS in total degree $p+q=3$ is trivial, which implies directly \eqref{eq:bordSpin8}. By the Künneth formula, also $H_p(B\Spin(8)\times B\Spin(8);A)=0$ for $p=1,2,3$, so the AHSS is also trivial and \eqref{eq:bordSpin8Spin8} follows.}
\begin{equation}\label{eq:bordSpin8Spin8}
    \Omega^\Spin_3(B \Spin(8) \times B\Spin(8))=0
\end{equation}
Given that \eqref{eq:bordSpin8} holds, the only non-trivial contribution to \eqref{eq:bordSpin8Spin8} could have come from a mixed anomaly between the right and left moving action. This shows that there is no such thing, and we can analyze $L$ and $R$ actions separately. Therefore for ease of notation, we consider only $L$ moving degrees of freedom for the rest of this Section. The argument we are about to present implies that the point group anomalies cancel separately on the left and on the right so in this sense an asymmetric action introduces no complications.

To compute the relevant $\eta$-invariant we use the Atiyah-Patodi-Singer index theorem \cite{Atiyah:1975jf,Atiyah:1976jg,Atiyah:1976qjr}.

For example, for a single chiral fermion transforming in a representation $\rho$ of $G$, which is a subrepresentation of some representation $\widetilde{\rho}$ of $\Spin(8)$
\begin{equation}\label{eq:APS1fermion}
    \eta(\rho,X) = \int_Y I_4[\tilde{\rho}] \qquad \text{ mod 1}
\end{equation}
where $I_4[\tilde{\rho}]$ is the anomaly polynomial associated with the representation $\widetilde{\rho}$. Of course \eqref{eq:APS1fermion} can be non-trivial for any given representation $\rho$. In fact for a left moving Majorana-Weyl fermion transforming in a real representation $\widetilde{\rho}$ it reads \cite{Bilal:2008qx}
\begin{equation}
    I_4^F[\widetilde{\rho}] = \left[\hat{A}(R) \text{ch}(F)\right]_4 = -\frac{\text{dim}(\widetilde{\rho})}{48}p_1(R) - \frac{1}{2}\text{Tr}_{\widetilde{\rho}^\C} F^2 
\end{equation}
where $R$ is the curvature of the tangent bundle $TY$, and $F$ is the curvature of the Spin(8) bundle on $Y$. By $p_1(R)$ we denote the Chern-Weil representation of the first Pontryagin class $p_1$, explicitly $p_1(R)= -\frac{1}{2}\text{Tr}R^2$. The Chern character is taken with respect to the complexified representation $\widetilde{\rho}^\C$
\footnote{Note that we use normalizations where the curvatures integrate to integers on closed manifolds, to avoid carrying factors of $2\pi$. Compared to the perhaps more common convention, they are obtained by substituting $F\mapsto F/ 2\pi$ and $R\mapsto R/2 \pi$.}.

In the Type II spectrum there are also the chiral ``coordinate'' bosons $X^i_{L/R}$. We can use the same trick of extending to a bounding manifold $Y$ to compute the anomaly e.g. through the methods of \cite{Hsieh:2020jpj}. The result is again that we can use a local calculation on $Y$, with a different polynomial.

For a left moving chiral boson transforming in a representation $\widetilde{\rho}$, the anomaly polynomial reads \cite{Alvarez-Gaume:1983ihn,Hsieh:2020jpj}
\begin{equation}
    I^B_4[\widetilde{\rho}] = \left[-\frac{1}{8}L(R) \text{ch}(F)\right]_4 = -\frac{\text{dim}(\widetilde{\rho})}{24}p_1(R) + \frac{1}{2}\text{Tr}_{\widetilde{\rho}^\C} F^2
\end{equation}

Now to finally specialize to the full Type II spectrum, in the left moving sector, the worldsheet bosons $X^\mu_L$ and fermions $\psi_L^\mu$ both transform in the fundamental vectorial representation $\widetilde{\rho} = \textbf{8}_v$ of $\Spin(8)$ \footnote{We are working here in the RNS formalism, so both worldsheet bosons and fermions are spacetime vectors. If we were to work in the Green-Schwarz formalism, worldsheet fermions would transform in the $\textbf{8}_s$ or $\textbf{8}_c$ representations depending on chirality. To define the lift of the $SO(8)$ action on fermions, one needs $w_2(\rho_B)=0$, which we assume to be the case to avoid the mixed anomaly anyway \cite{Delgado:2026qvy}. By triality, their second Chern class, and therefore 2D anomaly polynomial, is the same (see e.g. Appendix A of \cite{Petersson:2010qu}), so all considerations of this Section apply in the same way.}.

The anomaly polynomial for the left moving spectrum is therefore
\begin{equation}
    I^F_4[\tilde{\rho}] + I^B_4[\tilde{\rho}] = -\frac{1}{2}p_1(R)
\end{equation}
which one can see is purely gravitational. In particular, the gauge-dependent part vanishes exactly.

For a Type II orbifold the purely gravitational anomalies will be the same in the left- and right-moving sectors, up to an overall minus sign, so they cancel out. To focus only on the left movers, for the purposes of this Section we assume that the right-moving action is trivial.

Now we go back to the global anomaly induced by a generic discrete subgroup $G\rightarrow \Spin(8)$. To isolate the purely gauge anomaly, we compute the $\eta$-invariant for a virtual $G$-representation $\rho-1^{\oplus 8}$. This is the pullback under $\rho_F^*$ of the virtual $\textbf{8}_v - 1^{\oplus8}$ representation of $\Spin(8)$. Then we can 
compute the corresponding $\eta$-invariant as
\begin{equation}
   \mathcal{A}^{\text{TOT}}[X,\rho] = \int_Y \left( I_4^F[\textbf{8}_v - \textbf{1}^{\oplus8}] + I_4^B[\textbf{8}_v - \textbf{1}^{\oplus8}] \right) = 0 \qquad \text{ mod 1}
\end{equation}

In the right moving sector of course one can run the same argument with an overall minus sign in front of the anomaly polynomials, and the same cancellation holds.

To summarize, we see that due to supersymmetry, the bosonic and fermionic degrees of freedom in each sector are paired up in such a way that their anomalous phases cancel each other out in a Type II orbifold, individually in the $L$ and $R$ moving sectors. We stress that this holds for whatever finite subgroup $G$ of $\Spin(8)$ one acts upon them with.

Let us also stress that this result, while very general, is restricted to point group actions only, essentially because they act in the same way on bosonic and fermionic superpartners. A generic Type II orbifold however also has shifts, which the worldsheet fermions are completely blind to. Their action on bosons can therefore still be anomalous, as we shall see now.

\subsection{Pure shift symmetry} \label{sec:pureshift}

Before we consider a general space group, let us now focus on a pure shift symmetry given by $(v_L,v_R)$, and rederive the level matching condition for an order $N$ shift:
\begin{equation}\label{eq:levelmatchingshift}
    v^2_L-v^2_R \in \frac{2\Z}{N}
\end{equation}
as an anomaly cancellation condition.

To do so, we want to explicitly set up and compute the anomaly theory for the set of chiral bosons appearing in a Narain compactification. We follow the steps and conventions in \cite{Hsieh:2020jpj}, which apply for general chiral $p$-form fields.

A chiral compact boson is in this language a chiral, periodic $0$-form, which has a natural $\R/\Z \simeq U(1)$ shift symmetry given by $X \mapsto X + v$. In this sense $X$ naturally lives in a $U(1)$ bundle.

The anomaly theory for this $U(1)$ symmetry is given by a 3-dimensional level $\tfrac{1}{2}$ Chern-Simons theory, given roughly by:
\begin{equation}\label{eq:CS1boson}
    \mathcal{A}_B[A] \sim \frac{1}{2}\int_\mathcal{M} A \wedge \text{d}A 
\end{equation}
Here $A$ is a 1-form defined on the 3-dimensional manifold $\mathcal{M}$. It has a boundary mode which reproduces the self-dual field $X$. To make it more precise, one has to use differential cohomology, and define $\check{A}\in \check{H}^2(\mathcal{M})$. This language is necessary to describe discrete gauge transformations, so we adopt it here. We give a brief review of the definitions in \hyperref[app:cohomologies]{Appendix A}. In this Section we are only going to need a specific case of this general framework.
In this language, the anomaly theory is given schematically by
\begin{equation}\label{eq:anomaly1boson}
    \mathcal{A}_B[\check{A}] = \frac{1}{2}\int \check{A} *\check{A} 
\end{equation}
Here the integrated product $\int\check{A}*\check{A}$ is the natural $U(1)$ pairing in differential cohomology \cite{Hopkins:2002rd,Hsieh:2020jpj}. It is a well defined perfect pairing for general $U(1)$ connections $\check{A}$. Locally it reduces to the Chern-Simons functional \eqref{eq:CS1boson}, while for discrete bundles it reduces to the torsion pairing in singular cohomology $H^2(\mathcal{M};\Z)$. Since we work with discrete shifts, we will only need to compute this second case.

When taking discrete torsion classes into account, the division by two in \eqref{eq:anomaly1boson} does not quite make sense in general. The correct way of phrasing it is in terms of a quadratic refinement of the differential cohomology pairing, which in turn depends on a piece of topological information called a Wu structure. In $d=2$, one such structure is naturally provided by a choice of spin structure. We will soon see that this is not needed for the bosonic Narain theory, so we ignore this subtlety here.

In a toroidal compactification we always have multiple chiral bosons $X_L$ and $X_R$ living in  $U(1)^{2d} \simeq \R^{d,d}/\Gamma^{d,d}$, where $\Gamma^{d,d}$ is the Narain lattice, equipped with its even, signature $(d,d)$ inner product $g(\cdot,\cdot)$.

The corresponding backgrounds entering the anomaly theory are then lattice valued differential cochains $\check{A} \in \check{H}^2(\mathcal{M};\Gamma^{d,d})$.

The anomaly theory is given by tensoring the product \eqref{eq:anomaly1boson} with the inner product of the lattice \cite{Maloney:2020nni}. Choosing a basis for the underlying vector space $\R^{d,d}$, this reads:
\begin{equation}\label{eq:anomalyTHshift}
    \mathcal{A}[\check{A}^i] = \sum_{i,j}\frac{g_{ij}}{2}\int \check{A}^i * \check{A}^j 
\end{equation}

The pairing $g_{ij}$ is even, so the division by 2 in \eqref{eq:anomalyTHshift} is naturally well defined in this case. Since the choice of quadratic refinement in a 2D chiral boson theory is equivalent to a choice of spin structure, the fact that it is not needed here is a reflection that at this level the Narain theory is bosonic\footnote{We are implicitly always doing Type II compactifications here in this work. These considerations about the anomaly of the bosons would work equally well in heterotic theory and even in a bosonic string compactification, consistently with the fact that we are not picking a spin structure to define the anomaly theory. }, and therefore is well-defined even without a spin structure.

Let us comment now that for a generic orbifold action, things are more subtle. If one acts with rotations and shifts at the same time, the rotations naturally act on the shifts. The anomaly theory then has to take into account the full isometry group of the torus
\begin{equation}
    \text{Iso}(T^{d,d}) \simeq U(1)^{2d}\rtimes \text{Aut}(\Gamma^{d,d})
\end{equation}

In this case, the proper background entering \eqref{eq:anomalyTHshift} is a cochain valued in a local coefficient system defined by the action of the twists $\theta$ on the Narain lattice: $\check{A}\in \check{H}^2(\mathcal{M};\Gamma^{d,d}_{\theta})$. We will come back to this later when needed. For now let us consider only an untwisted coefficient system.

To recover the level matching condition for the consistency of orbifolds, we need to evaluate \eqref{eq:anomalyTHshift} on an appropriate background. When constructing an orbifold, we of course do not need all shifts in $U(1)^{2d}$ to be anomaly free, but rather only a discrete subgroup.

For a discrete order $N$ shift, this is a $\Z_N \hookrightarrow U(1)^{2d}$ subgroup. Pulling back the anomaly theory along this inclusion, we get an anomaly of a discrete symmetry. As discussed at length above, it will therefore be a bordism invariant of $\Omega_3^\Spin(B\Z_N)$.

We are thus allowed to compute it on the bordism generators, one of which is given as usual by a lens space with holonomy implementing the shift
\begin{equation}\label{eq:1overNshift}
    v =(v_L,v_R) \in \frac{1}{N} \Gamma^{d,d}
\end{equation}
When evaluating \eqref{eq:anomalyTHshift} on flat connections, we can use $\check{H}^2_\text{flat}(X)\simeq H^1(X;U(1))$. Then on a lens space the differential cohomology pairing in \eqref{eq:anomalyTHshift} is just the torsion pairing in cohomology since $H^1(L_N^3;U(1))\simeq H^2(L_N^3;\Z)\simeq \Z_N$:
\begin{equation} \label{eq:lensspacepairing}
    \begin{aligned}
        \ell(\cdot,\cdot)_{L^3_N}:&H^2(L_N^3;\Z) \times H^2(L_N^3;\Z) \longrightarrow U(1) \\
        &(m\alpha,n \alpha) \longmapsto \frac{mn}{N} \quad \text{ mod 1}
    \end{aligned}
\end{equation}
Here $\alpha$ is the generator of $H^2(L_N^3;\Z)$ such that $\ell(\alpha,\alpha) = \frac{1}{N}$. Then we represent the shift \eqref{eq:1overNshift} as a holonomy
\begin{equation}
    v = \lambda \otimes \alpha, \qquad \text{for some } \lambda \in \Gamma^{d,d}
\end{equation}
around the cycle generating $H_1(L_N^3)\simeq\Z_N$.
We use the torsion pairing and the lattice inner product in \eqref{eq:anomalyTHshift} to write
\begin{equation}
    \mathcal{A}_B[v][L_N^3] = \frac{1}{2}g(\lambda,\lambda) \ell(\alpha, \alpha) = \frac{\lambda^2}{2N} = \frac{N v^2}{2} = \frac{N}{2}(v^2_L-v^2_R) 
\end{equation}
Demanding that this vanishes mod 1 reproduces precisely the level matching condition \eqref{eq:levelmatchingshift}.

\subsubsection{Example: circle compactification} \label{sec:circle_example}

Let us work out the anomaly theory explicitly for an $S^1$ compactification. At the self-dual radius the Narain lattice is
\begin{equation}
    \begin{aligned}
        \Gamma^{1,1} = \Gamma^{1,1}(A_1) &= \{ (p_L,p_R) \in \Lambda_W(A_1)\times \Lambda_W(A_1) \, \big{|} \, p_L-p_R \in \Lambda_R(A_1) \} \\
        &= \{ (p_L,p_R) \in \tfrac{1}{\sqrt{2}} \, \Z^2 \, \big{|} \, p_L-p_R \in \sqrt{2}\, \Z \}
    \end{aligned}
\end{equation}
Consistently with the general case above, the total anomaly in this basis is the difference between the left and right moving anomalies:
\begin{equation}
    \mathcal{A}[\check{A}_L,\check{A}_R] = \frac{1}{2}\int \left( \check{A}_L *\check{A}_L - \check{A}_R*\check{A}_R \right)
\end{equation}
It is instructive to alternatively define the momentum and winding basis
\begin{equation}
    k = \frac{p_L+p_R}{\sqrt{2}}\,, \qquad w = \frac{p_L-p_R}{\sqrt{2}},
\end{equation}
in which the pairing is the usual one
\begin{equation}
    |(k,w)|^2 = (k \, w)
            \begin{pmatrix}
            0 & 1 \\
            1 & 0 
            \end{pmatrix}
            \begin{pmatrix}
            k  \\
            w  
            \end{pmatrix}
            = 2kw
\end{equation}
In this basis the anomaly theory above looks like
\begin{equation}
    \mathcal{A}[\check{A}_k,\check{A}_w] = \int \check{A}_k * \check{A}_w
\end{equation}
which is the standard result: the $U(1)_k \times U(1)_w$ momentum-winding symmetry has a mixed 't Hooft anomaly between the two factors, which are individually anomaly free.

In fact we can compute the anomaly as above for a geometric, i.e. purely momentum, shift
\begin{equation}
    v_k = \left(\frac{a}{N},0 \right)
\end{equation}
and find it is automatically anomaly free since by the same steps as above
\begin{equation}
    \mathcal{A}[\check{A}_k,\check{A}_w=0][L^3_N] = \frac{N}{2}v_k^2 = 0 
\end{equation}
In the chiral boson picture, this is equivalent to setting $v_L = v_R$, which is also manifestly anomaly free.

For a pure winding shift the same reasoning applies. In fact, this is nothing but a geometric shift in the T-dual picture.
\subsection{Cyclic group with both rotation and shift} \label{sec:twist+shift}

Let us now consider a cyclic group $\Z_N$, acting with both rotations and shifts. For the purposes of this Section it is sufficient to consider a purely left moving action. To generalize to any asymmetric action, as usual, the full anomaly will be the difference between the left and right moving contributions.

Consider then a group element acting as an affine transformation \begin{equation}
   g: X_L \mapsto X'_L = \theta X_L+v_L.
\end{equation}

If the action factorizes, i.e. the twist $\theta$ and shift $v$ act on different components of the vector $X_L$, then we can just take the results of the previous two Sections and sum them, since the anomalies are independent.

The interesting case is when there is some component of $X_L$ which gets acted upon by both rotations and translations. The claim is that on these components, the shift does not matter. Let us first give a more intuitive argument. The idea is that through a redefinition of the origin in $T^d\simeq \R^d/\Lambda$ one can always go back to the factorized case. This was already implicit in the level matching condition \eqref{eq:modInv} through the projection $v^*$ on the invariant space of $\theta$. The following short calculation appeared already in \cite{Larotonda:2026hxy}.

Let us define a new coordinate $Y = X+b$ and look at the induced transformation:
\begin{equation}
    gY = Y' = X' + b = \theta (Y-b) + v + b = \theta Y + v - (\theta-1)b.
\end{equation}
In order to reabsorb the shift and get a pure rotational action one needs to solve for $b$ in 
\begin{equation}\label{eq:absorbshift}
    v-(\theta-1)b = 0\,.
\end{equation}
To do so, decompose $ v = v^* + v^\perp $ into its invariant component $ \theta \, v^* =v^* $ and its orthogonal complement, and the same for $b = b^* + b^\perp$. It is then clear that we can solve \eqref{eq:absorbshift} only in the orthogonal components, and uniquely so given $\theta$ and $v$. Therefore one can always redefine the coordinates to get rid of a shift in a non $\theta$-invariant component of $v$. Such a component should therefore not enter the anomaly, since the anomaly cannot depend on this choice of origin of $T^{d}$.

This justifies the projection of shifts on invariant components of $\theta$.

We can also give an interpretation in terms of twisted coefficients. When computing \eqref{eq:anomalyTHshift} on a background bundle that includes a rotational action $\theta \in SO(d)$, the shifts $\check{v}$ become valued in the local coefficient system $\Z^d_\theta$. We can then compute \eqref{eq:anomalyTHshift} on a lens space $L_N^3$ with holonomy valued in this coefficient system. Using the formulae derived in \hyperref[app:lens_space_localcoeffs]{Appendix A.2.1} we see that
\begin{equation}\label{eq:H2_lens_space}
    H^2(L_N^3;\Z^d_\theta) \simeq \frac{\text{ker}(1-\theta)}{\text{Im}(\mathcal{N}(\theta))}
\end{equation}
where the norm $\mathcal{N}(\theta)$ is defined in \eqref{eq:def_norm} as $\mathcal{N(\theta)}= 1 + \theta+ ... + \theta^{N-1}$.

In particular, \eqref{eq:H2_lens_space} is a quotient of $\ker(1-\theta)$, which again justifies, directly from the point of view of the anomaly theory, the projection to the $\theta$-invariant components of shift
vectors. If the twist $\theta$ preserves the pairing on $\Gamma^{d,d}$, which is always the case for us by assumption, the pairing on these twisted cocycles is the one naturally inherited by restricting to the subspace $\ker(1-\theta) \subset \Z^{d}_\theta$.

On an invariant vector $v^* \in \ker(1-\theta)$, the norm $\mathcal{N}$ acts as multiplication by $N$
\begin{equation}
    \mathcal{N}(\theta) v^* = N v^*
\end{equation}
so the quotient in \eqref{eq:H2_lens_space} reflects that the shift's contributions to the anomaly are of finite order dividing $N$.

This second point of view is in fact more rigorous and easier to generalize to non-abelian groups. We will do this explicitly in \hyperref[sec:Q8_example]{Section 5} to compute the anomaly of a specific orbifold.

Summarizing, for a cyclic Type II orbifold, we can use the results of \hyperref[sec:pointgroupTII]{Section 3.1} and \hyperref[sec:pureshift]{Section 3.2}, together with the projection to $v^*$ we argued for in this Section, to write the full  anomaly cancellation conditions for an order $N$ element $g = (\theta,v)$ to be
\begin{equation}
    w_2(\theta_L)=w_2(\theta_R)=0 \qquad \text{ and } \qquad (v_L^*)^2-(v_R^*)^2 \in \frac{2 \Z}{N}
\end{equation}
where by slight abuse of notation we denoted as $\theta_{L/R}$ the $\Z_N$ representations defined by the twists $\theta_{L/R}$.

\subsection{General orbifold space group}

For a general space group, it is harder to be exhaustive, so we will restrict ourselves to some general comments, and then work out some examples in detail.
Denoting the point group as $P_G$ and the subgroup of translations as $T$, the space group $S_G$ is an extension
\begin{equation}
    0 \longrightarrow T \longrightarrow S_G \xrightarrow[]{\,\,\pi\,\,} P_G \longrightarrow 0
\end{equation}
which does not necessarily split. In the case where it does split, the space group is a semidirect product $S_G = T \rtimes P_G$ and the results of \hyperref[sec:semidirect]{Section 4} apply. In this case we can describe the possible anomalies to some degree.

The bordism group splits as
\begin{equation}
    \Omega_3^\Spin(BS_G) \simeq  \Omega_3^\Spin(BP_G) \oplus \ker(\pi_*)
\end{equation}
The first summand $\Omega_3^\Spin(BP_G)$ represents the purely rotational anomalies. As shown in \hyperref[sec:pointgroupTII]{Section 3.1}, the associated anomaly vanishes for any Type II model. The second summand is where non-trivial anomalies can arise.

In some simple cases we can be more explicit. As shown in \hyperref[sec:semidirect]{Section 4}, if we assume that the orders of $P_G$ and $T$ are coprime, then
\begin{equation}\label{eq:coinvariant_translations}
    \ker(\pi_*) = \Omega_3^\Spin(BT)_{(P_G)}
\end{equation}
where the subscript $P_G$ means taking coinvariants. We explain this in detail in the following Section, but for now the important point is that it is a quotient of the bordism group associated to the abelian group of pure translations, so all anomalies are prevented by imposing level matching on each element \cite{Grigoletto:2021zyv}. The projection to $P_G$-coinvariants simply means that some of these conditions are not independent when extending $T$ to the full space group $S_G$, since some cyclic subgroups of $T$ are conjugated into each other by $P_G$.

In general, when $\gcd(|T|,|P_G|)\neq1$, the summand $\ker(\pi_*)$ is more complicated. Some generators of \eqref{eq:coinvariant_translations} can be quotiented out, some new genuinely mixed anomalies between $P_G$ and $T$ can arise, and there may be a non-trivial extension between these new kinds of generators and \eqref{eq:coinvariant_translations}.

The anomaly associated to $\ker(\pi_*)$ can genuinely give new anomalies, even for relatively simple groups. Some of these anomalies are explicitly independent of level matching, as we will show in the example in \hyperref[sec:Q8_example]{Section 5}. From the point of view of the anomaly theory, the mechanism is similar to what we saw in the cyclic case of \hyperref[sec:twist+shift]{Section 3.3}: the inclusion of both shifts and rotational actions makes it so that the shifts live in a twisted coefficient system. When computing the anomaly theory, this can not only remove some contribution, as it happened in the $G= \Z_N$ case, but it can also add new ones independent of level matching. This happens already for $G=Q_8$, which is the smallest non-abelian group that evades the simple bordism analysis of \hyperref[sec:semidirect]{Section 4}.

\subsection{Three-dimensional bordism and mapping tori}\label{sec:gen_mapping_tori}

From a string perturbation theory point of view, one could argue that finding an anomaly on some bordism generator $X$ is not enough. After all, if the anomaly vanished on all mapping tori $\mathcal{M}[\varphi,\Sigma_g]$, defined in \eqref{eq:mapping_torus_def}, one could think that the partition function is well defined at all genera $g$. We want to show in this Section that this situation cannot arise for Type II theories. The technical reason is that $\Omega_3^{SO}(BG)$ is generated by mapping tori. This means that in this context Dai-Freed anomalies are not strictly more general than traditional ones, since one does not have to allow for a change of topology.

This follows from results in \cite{KarrasKreckNeumannOssa1973}. Let us review them quickly, omitting proofs. For more details, see directly \cite{KarrasKreckNeumannOssa1973}. The objects of study of \cite{KarrasKreckNeumannOssa1973} are so-called SK groups. They are invariants of manifolds under ``cutting and pasting''. This means taking a closed manifold $\mathcal{M}$, cutting it along a closed submanifold $\mathcal{N}\subset \mathcal{M}$ of codimension 1 to obtain a manifold $\widetilde{\mathcal{M}}$ with disconnected boundary $\mathcal{N} \sqcup \mathcal{N}$, and gluing the two sides again, but through some other diffeomorphism $\mathcal{N}\rightarrow \mathcal{N}$ to obtain a different manifold $\mathcal{M}'$\footnote{A pictorial example of this procedure is (dropping the requirement of orientability of course) how one builds a Möbius strip by cutting a cylinder $S^1\times \R$ along the $S^1$ direction and gluing it back after a 180° twist of the $\R$ factor.}. One calls the group of such invariants for $d$-dimensional manifolds $SK_d$. We only need two results from the same reference. The first one, Theorem 1.2, says that there is an exact sequence
\begin{equation}\label{eq:mapping_tori_sequence}
    0 \longrightarrow MT_d(X) \longrightarrow \Omega^{SO}_d(X) \longrightarrow \overline{SK}_{d}(X) \longrightarrow 0
\end{equation}
where by $MT_d$ we denote the subgroup of $\Omega_d^{SO}(X)$ generated by mapping tori, and $\overline{SK}_d$ is the quotient of $SK_d$ by bordism relations. Furthermore, all groups in the sequence are equipped with maps to some topological space $X$, which for us will be a classifying space $X=BG$.
The second result, Theorem 6.2, says that for $d =2n+1 $ odd and $d\neq 5$:
\begin{equation}
    SK_{2n+1}(X) =0 \qquad \text{ at least for } 2n+1 \neq 5
\end{equation}
In particular using this in the sequence \eqref{eq:mapping_tori_sequence} tells us that three-dimensional oriented bordisms are fully generated by mapping tori:
\begin{equation}\label{eq:mappingT_generation}
    \Omega_3^{SO}(BG) = MT_3(BG)
\end{equation}

Now suppose that the anomaly of our worldsheet theory is detected by an invariant of oriented bordism, calculated on a generator $X_\mathcal{A}$. This is true in Type II theories since, as we argued extensively above, the anomalous phases can only come from the action of shifts on the chiral bosons, whose anomaly theory \eqref{eq:anomalyTHshift} does not depend on a spin structure. More mathematically, the anomaly theory factors through the forgetful map $\Omega^\Spin_3(BG) \rightarrow \Omega^{SO}_3(BG)$.

Then one uses \eqref{eq:mappingT_generation} to write the anomaly as
\begin{equation}
    \mathcal{A}[X_\mathcal{A}] = \sum_i c_i \mathcal{A}[\mathcal{M}_i]
\end{equation}
where $\mathcal{M}_i$ are all mapping tori. Now since the left hand side $\mathcal{A}[X_\mathcal{A}]$ is non-zero by construction, we conclude that for at least one of the mapping tori $\mathcal{M}_i$, the anomaly does not vanish:
\begin{equation}
    \mathcal{A}[\mathcal{M}_i] \neq 0
\end{equation}
This means that in Type II theories, whenever there is a Dai-Freed anomaly, the partition function is not well-defined at some order in the loop expansion.

In \hyperref[sec:Q8_example]{Section 5} we build an example in which the genus 1 anomaly vanishes explicitly. The argument of this Section implies that at some genus $g\geq2$ the partition function stops being well-defined.

For more general CFTs the argument in this Section is not necessarily enough, since the results of \cite{KarrasKreckNeumannOssa1973} do not cover spin bordisms. What could fail is the extension of the spin structure over the bordism connecting the arbitrary generator $X_\mathcal{A}$ and the mapping tori $\mathcal{M}_i$.

For $G$ of odd order one has that $\Omega^\Spin_3(BG) \simeq \Omega_3^{SO}(BG)$ so in that case there can be no subtlety. For groups with factors of even order this equivalence does not hold. While we suspect that the final result is the same and the detection of anomalies for 2D fermionic CFTs can still be fully completed by mapping tori, we cannot at present make a definitive statement about it.

\subsection{A remark about lifting lattice automorphisms to CFT symmetries}

In the rest of this work so far, we have made a subtle implicit assumption. We have taken the space group $S_G$, which we recall we have defined as a symmetry of the Narain moduli space, to act as a symmetry group $S_G$ on the full CFT data. This is not necessarily true. Reference \cite{Harvey:2017rko} discusses this subtlety in great detail, while we only give a sketch here.

The idea is that it is not enough to define the action of a symmetry on the Narain lattice $\Gamma$ and its underlying vector space $\Gamma \otimes \R$. This naturally only gives a well-defined action on the oscillator modes. One has to define an action on the momentum vertex operator algebra, which mathematically is isomorphic to the group algebra $\C[\Gamma]$, generated by states
\begin{equation}
    \ket{p}, \quad p \in \Gamma^{d,d}
\end{equation}
One usually assumes that for any point group element $g\in \text{Aut}(\Gamma^{d,d})$ it is possible to define an operator $U(g)$ such that
\begin{equation}
    U(g)\ket{p} = \ket{g(p)}
\end{equation}
If this is true, then $P_G$ lifts to an isomorphic subgroup of the automorphisms of the Narain CFT, and the machinery of \hyperref[sec:as_orbifolds]{Section 2} and \hyperref[sec:TypeII_anomalies]{Section 3} works as described. As explained in \cite{Harvey:2017rko}, the existence of such a lift can fail when the orbifold action has even order elements. What can happen is that the order of such elements doubles in the actual action on the CFT state space. This happens for $g$ of even order $N$ if there is some $p\in \Gamma^{d,d}$ such that
\begin{equation} \label{eq:nontrivial_CFT_lift}
    p\cdot g^{N/2}(p) = 1 \quad \text{mod 2}
\end{equation}
The negation of this condition appears often in the literature as a consistency condition for a $\Z_N$ orbifold with $N$ even. We have not included it in our previous discussion since the result of \cite{Harvey:2017rko} implies that an orbifold like this is actually perfectly consistent, but rather than a $\Z_N$ orbifold it is better described as a $\Z_{2N}$ orbifold.

For a non-cyclic orbifold, imposing that \eqref{eq:nontrivial_CFT_lift} does not happen ensures the lift of $P_G$ to an honest CFT symmetry. We will not consider this case in explicit detail in this work, but having this order doubling for some $g$ does not signal an inconsistency of the quotient, nor should it be considered an anomaly. This is in contrast to the order doubling on fermions that $w_2(\rho_B)\neq0$ would generate, which does give an anomalous phase, as discussed at length at the beginning of this Section. It simply is an indication that the symmetry group of the quantum theory is larger than what one would naively expect, as the order doubling gives a $\Z_2$ extension
\begin{equation}
    0\longrightarrow \Z_2 \longrightarrow \widetilde{S}_G \longrightarrow S_G \longrightarrow0
\end{equation}
The analysis of this work is therefore, at least in principle, straightforward to apply to $\widetilde{S}_G$ in those cases if the lift is explicitly known.

\section{Bordisms of semidirect products and level matching} \label{sec:semidirect}

In this Section we want to develop some statements about bordism groups $\Omega_3^\Spin(BG)$ for $G$ a semidirect product of the form
\begin{equation}
    G = N \rtimes H
\end{equation}
For toroidal orbifolds, a lot of affine groups acting on $T^d$ can be put in this form. The typical case in which the group is a semidirect product is where $H$ is the point group $P_G$ of rotations, and $N=T$ is a group of pure translations. If for example there is no element acting with both rotations and shifts, then the splitting is automatic since $P_G$ is a subgroup of $S_G$. Even when there are elements acting with both rotations and shifts, one can still get a split extension in a lot of cases.

More broadly, the results we give can be used to compute some bordism groups fully in some simple cases, and in general to detect whether genuine anomalies beyond level matching can even occur in the first place.

Concretely, if the bordism group $\Omega^\Spin_3(BG)$ can be generated fully by lens spaces with holonomies associated to a cyclic subgroup of $G$, by the analysis of \hyperref[sec:TypeII_anomalies]{Section 3} level matching is guaranteed to be enough. More abstractly, we want to check if the bordism is fully generated by the images under inclusion of some $\Omega_3^\Spin(B\Z_k)$.

Under some assumptions on $G$, we can show this to be the case, so that one does not even have to compute the specific anomaly theory using the specific action of $G$ on the field content: the bordism result is enough, and it only needs the abstract group structure of $G$.

A common class of groups that fall in this kind of analysis are the dihedral groups $D_{2n}$ and some dicyclic groups $Dic_{4n}$, for which we find that level matching is guaranteed to work.

Unfortunately, this kind of analysis fails already for relatively simple non-abelian groups. We show this at the bordism level directly for a semidirect product of the form $\Z_{2^a} \rtimes \Z_{2^b}$ in \hyperref[sec:p=2]{Section  4.1.2}. Later, in \hyperref[sec:Q8_example]{Section 5} we give an explicitly anomalous model for the smallest group which cannot be put in semidirect product form, the quaternionic group $Q_8$.

The first result we want to state is a straightforward consequence of the map $G\mapsto \Omega^\Spin_d(BG)$ being functorial, and it works in general dimension $d$. This has already been used for anomaly computations in \cite{Davighi:2020uab,Grigoletto:2021zyv}, and appeared earlier in the math literature in e.g. \cite{CegarraGarciaCalcinesOrtega2002}.

\textbf{Lemma.} Let $G = N \rtimes H$, and let $i:H\rightarrow G$ be the inclusion as a subgroup. Then the induced map on bordism
\begin{equation}
    i_*:\Omega_d^\Spin(BH) \rightarrow\Omega_d^\Spin(BG)
\end{equation}
is injective.

\begin{proof}
    Having a semidirect product structure is equivalent to the sequence 
\begin{equation}\label{eq:semidirect}
    0 \rightarrow N \rightarrow G \xrightarrow{\pi} H \rightarrow0
\end{equation}
being split exact. The section $s:H\rightarrow G$ can be taken to be the inclusion $i$ of $H$ as a subgroup of $G$. We can then extend the sequence as
\begin{equation}
\begin{tikzcd}
    0 \arrow[r] & N \arrow[r] & G \arrow[r, "\pi"] & H \arrow[r] & 0 \,,\\
        & & & H \arrow[u, equal] \arrow[ul, "i", hook] & 
\end{tikzcd}
\end{equation}
and apply the bordism functor to the triangle subdiagram to obtain
\begin{equation}
   \begin{tikzcd}
         \Omega_d^\Spin(BG) \arrow[r, "\pi_*"] & \Omega_d^\Spin(BH) & \\
         & \Omega_d^\Spin(BH) \arrow[u, equal] \arrow[ul, "i_*"] & 
    \end{tikzcd}\,.
\end{equation}
This gives the result since if $i_*(x) = i_*(y)$ the diagram implies
\begin{equation}
    \pi_*(i_*(x))=x = y = \pi_*(i_*(y))
\end{equation}
\end{proof}

Under some conditions, we can also use the normal subgroup $N$ to get generators. To this end, the main calculational tool is a generalized homology Serre spectral sequence, see Chapter 9 of \cite{Davis:2001woh} for a detailed introduction.
The idea is the following. The semidirect product structure \eqref{eq:semidirect} induces a fibration of classifying spaces
\begin{equation}\label{eq:fibration}
    BN\longrightarrow BG \longrightarrow BH 
\end{equation}
The base $BH$ has fundamental group $\pi_1(BH)\simeq H$, and the holonomies around each cycle are given as conjugation by the corresponding element $h \in H$, which has a well defined action on the fiber $BN$ since $N$ is normal.

Then we can set up a Serre-Atiyah-Hirzebruch spectral sequence with
\begin{equation}\label{eq:Serre}
    E_{p,q}^2 = H_p(BH;\Omega_q^\Spin(BN))
\end{equation}
where the coefficients $\Omega_q^\Spin(BN)$ are to be understood as a local system with holonomies induced by the $H$-action we just described, i.e. by conjugation $n \mapsto hnh^{-1}$. We review how (co)homology with local coefficients works in \hyperref[app:cohomologies]{Appendix A}, and work out some examples explicitly later on.

From this perspective, we can recover the result of the Lemma above as follows. $BN$ is connected, so the bordism in the coefficients of \eqref{eq:Serre} splits as usual as
\begin{equation}
    \Omega_q^\Spin(BN) \simeq \Omega_q^\Spin(pt) \oplus \widetilde{\Omega}_q^\Spin(BN) \,
\end{equation}
also as an $H$-module, since the action of $H$ is trivial on the first summand. So the spectral sequence \eqref{eq:Serre} contains as a subsequence
\begin{equation}
    E^2_{p,q}(BH) = H_p(BH;\Omega_q^\Spin(pt))
\end{equation}
which is nothing but the ordinary Atiyah-Hirzebruch spectral sequence computing $\Omega_3^\Spin(BH)$. This implies, as derived above, that $\Omega_3^\Spin(BH)$ is a direct summand of $\Omega_3^\Spin(BG)$.

Therefore from now on we consider the coefficients in \eqref{eq:Serre} to be the reduced bordisms $\widetilde{\Omega}_q^\Spin(BN)$. We call the corresponding reduced sequence $\widetilde{E}_{p,q}$.

To compute anomalies we are ultimately interested in computing $\Omega_3^\Spin(BG)$ in dimension 3, so let us consider the potential contributions to $\widetilde{E}^2_{p,q}$ in degree
$p+q=3$. These are
\begin{equation}\label{eq:E2page}
    \widetilde{E}^2_{p,q} \bigg{|}_{p+q=3} =
    \begin{cases}
        H_3(BH;\widetilde{\Omega}_0^\Spin(BN)) =0 \\
        H_2(BH;\widetilde{\Omega}_1^\Spin(BN)) \\
        H_1(BH;\widetilde{\Omega}_2^\Spin(BN)) \\
        H_0(BH;\widetilde{\Omega}_3^\Spin(BN)) \\
    \end{cases}
\end{equation}

The first line is trivially zero since $\widetilde{\Omega}^\Spin_0(BN)=0$. The last one has a clean universal expression from the basic definitions of homology in local coefficients: it is given by the $H$-coinvariants
\begin{equation} \label{eq:E03_coinvs}
    H_0(BH; \widetilde{\Omega}^\Spin_3(BN)) = \widetilde{\Omega}^\Spin_3(BN)_{(H)} \,,
\end{equation}
defined as follows. For an $H$-module $M$, the set of coinvariants $M_H$ is defined as
\begin{equation}
    M_H = \frac{M}{\langle hm-m \rangle}
\end{equation}

This has a clean geometric interpretation. $\Omega_3^\Spin(BN)$ represents manifolds equipped with a principal $N$-bundle. To promote this to a $G$-bundle, one has to take into account how $H$ acts on $N$-bundles. Bundles that are therefore not equivalent when seen as $N$-bundles can be conjugated into each other by $H$, and therefore be equivalent as $G$-bundles. We will see a clear example of this later.

This gives us a clean set of candidates for bordism generators of $\Omega^\Spin_3(BG)$, but let us note that these elements in $\widetilde{E}^2_{p,q}$ are not guaranteed to survive all the way to $\widetilde{E}_{p,q}^\infty$, since they may get killed by differentials. In particular, there are two potentially non-trivial ones:
\begin{equation}\label{eq:differentials}
    \begin{aligned}
        d_2:\widetilde{E}^2_{2,2} \longrightarrow \widetilde{E}^2_{0,3} \\
        d_3:\widetilde{E}^3_{3,1}\longrightarrow \widetilde{E}^3_{0,3}
    \end{aligned}
\end{equation}
These do not vanish on general grounds. 
Furthermore, even should one get the $\widetilde{E}^\infty$ page, the extension problem to get $\Omega^\Spin_3(BG)$ is not necessarily trivial.

To proceed further, we make some assumptions on $N$ and $H$. The first result one can prove is also valid in general dimensions:

\textbf{Proposition.} Let $G = N \rtimes H$, and let  the orders $|N|$ and $ |H|$ of the two factors be coprime, i.e. $\gcd(|N|,|H|)=1$. Then for $d>0$

\begin{equation}\label{eq:Ninclusion}
    \Omega_d^\Spin(BG) \simeq \Omega_d^\Spin(BH) \oplus \widetilde{\Omega}_d^\Spin(BN)_{(H)} \,.
\end{equation}

\begin{proof}
    The first summand comes from the previous Lemma, so we only need to worry about the second one. We need to show that \eqref{eq:E03_coinvs} survives the potential differentials, and that there are no other contributions from other terms in \eqref{eq:E2page}. The relevant fact is that for any finite group $G$, both group homology $H_p(BG)$ for $p>0$ and the reduced bordism group $\widetilde{\Omega}_d^\Spin(BG)$ are torsion, and $|G|$-primary. This means that the order of each element can only be a product of factors of $|G|$. In particular, this means that there is no component of order coprime to $|G|$.

Since this is true separately for $N$ and $H$, the Universal Coefficient Theorem immediately implies that whenever both $p,q>0$ then
\begin{equation}\label{eq:group_coho_coprime}
    H_p(BH;\widetilde{\Omega}_q^\Spin(BN)) = 0
\end{equation}
This therefore kills the relevant entries $\widetilde{E}^2_{2,1} = \widetilde{E}^2_{1,2}= \widetilde{E}^2_{2,2}= \widetilde{E}^3_{3,1}=0$, and the claim follows in $d=3$. For higher $d$ the proof is exactly the same. The only contributions to the AHSS in total degree $d$ are $\widetilde{E}_{0,d}^2$ and $E_{d,0}^2$, and by \eqref{eq:group_coho_coprime} they survive until the $\infty$-page, giving the two summands in \eqref{eq:Ninclusion}.
\end{proof}

\subsection{Examples: Semidirect products of cyclic groups}

For specific classes of groups we can also be exhaustive. As an example, we take groups which are built as semidirect products of two cyclic groups
\begin{equation}
    G = \Z_m \rtimes \Z_n
\end{equation}
By Sunzi's Remainder Theorem cyclic groups split prime by prime as
\begin{equation}
    \Z_n = \bigoplus_{p|n} \Z_{p^{\alpha_p}} \qquad \text{ for } \qquad n = \prod_{p} p^{\alpha_p}\,,
\end{equation}
and by the Proposition above we are allowed to look at bordism by localizing at each prime individually.

We therefore restrict to
\begin{equation}
    m = p^a, \qquad n = p^b
\end{equation}
and define a semidirect product by a presentation
\begin{equation} \label{eq:presentationZmZn}
        G_{a,b,r}= \langle x,y \, \big{|} \, x^{p^a} = y^{p^b} = 1, yxy^{-1} = x^{r} \rangle
\end{equation}

\subsubsection{Odd \texorpdfstring{$p$}{p}}\label{sec:oddp}

Let us start by restricting ourselves to odd primes $p$. This makes the calculations much easier since in three dimensions there is an isomorphism
\begin{equation}
    \Omega_3^\Spin(BG) \big{|}_{|G| \text{ odd}} \simeq H_3(G;\Z)
\end{equation}
so all the computations of this Section can be done in group (co-)homology directly. Because of this, and since we are ultimately interested in the bordism invariants and generators, we will interchangeably use bordism groups and (co-)homology groups.

It is a simple exercise in finite group theory to show that the inequivalent choices of $r$ in \eqref{eq:presentationZmZn}, up to isomorphisms of $G$, can be represented by taking
\begin{equation}
    r \in \{1,1+p^{a-c}\} \qquad \text{ for } \qquad c = 1,2,...,\text{min}(a-1,b)
\end{equation}
So we label the different options of semidirect products by three integers $a,b,c$ as 
\begin{equation}
    G_{a,b,c} = \langle x,y \, \big{|} \, x^{p^a} = y^{p^b} = 1, yxy^{-1} = x^{1+p^{a-c}} \rangle
\end{equation}
We find that the relevant bordism group is 
\begin{equation}
    \Omega_3^\Spin(BG_{a,b,c}) \simeq \Z_{p^b} \oplus \Z_{p^{a-c}} \oplus \Z_{p^{\text{min}(a,b)-c}} 
\end{equation}
which is fully generated by lens spaces, with holonomy turned on for the elements $y,x$ and $xy$ respectively:
\begin{equation}
     \Omega_3^\Spin(BG_{a,b,c}) \simeq \langle L^3_{p^b}[y], L^3_{p^{a}}[x], L^3_{p^{\text{max}(a,b)}}[xy] \,\rangle
\end{equation}
The proof of this statement through the AHSS can be found in \hyperref[sec:calculations]{Appendix C}. The point for us is that the bordism is fully generated by cyclic subgroups, so level matching is enough to prove anomaly cancellation for any $G_{a,b,c}$ orbifold.

\subsubsection{\texorpdfstring{$p=2$}{p=2}}\label{sec:p=2}

For the even order case $p=2$, we use the same presentation \eqref{eq:presentationZmZn}. The difference is that there are more options for  the parameter $r$, since 
\begin{equation}
    \text{Aut}(\Z_{2^a}) = (\Z_{2^a})^\times = \Z_2 \times \Z_{2^{a-2}}
\end{equation}
These can be parametrized by a larger set
\begin{equation}
    r \in \left\{\pm 1 + 2^{a-c} \right\} , \qquad c = 1,...,\text{min}(a-2,b)
\end{equation}
Thus the inequivalent presentations are
\begin{equation}\label{eq:presentation_p2}
    G_{a,b,c}^\pm = \langle x,y \, \big{|} \, x^{2^a} = y^{2^b} = 1, yxy^{-1} = x^{\pm1+2^{a-c}} \rangle
\end{equation}

The calculation of the bordism group is considerably more involved, as there are many more non-vanishing entries in the AHSS. The full proof can be found in \hyperref[sec:calculations]{Appendix C}, while the results depending on the value of $r$ are summarized in \hyperref[tab:spin-bordism-metacyclic-two]{Table 1}. 

The generators in the table are defined as follows. $L[g]$ is the usual lens space $S^3/\Z_{k}$ with holonomy turned on for the element $g\in G$, with $k$ the order of $g$. More precisely, the action defining it is
\begin{equation}
    L=L_{k}^3:  (z_1,z_2) \longmapsto (\zeta z_1,\zeta z_2), \quad \text{ for }\quad\zeta = e^{2\pi i/k}
\end{equation}
In addition, one can define another lens space $\widetilde{L}$ by the following action:
\begin{equation}
    \widetilde{L}_{k}^3:  (z_1,z_2) \longmapsto (\zeta z_1,\zeta^3 z_2)
\end{equation}
The bordism generator $\omega[g]$ is obtained by a linear combination of these two lens spaces:
\begin{equation}\label{eq:omegacombination}
     \omega = [L] - 3 [\widetilde{L}]
\end{equation}
both with holonomy turned on for the same element $g$.

Finally, the generator $M$ is a particular mapping torus $M\rightarrow S^1$ with fiber a two-torus $T^2$. We define it precisely, with its monodromy around the base circle and the flat $G$-bundle on top of it, in \hyperref[sec:calculations]{Appendix C}. We prove in \hyperref[sec:calculations]{Appendix C} that this generator, apart from the case $r=-1$, cannot be replaced by any linear combination of lens spaces.

This means that it is not inherited from any cyclic subgroup in $G$, and in \hyperref[sec:calculations]{Appendix C} we show that it is also not inherited from any abelian subgroup of rank 2, when those exist, so its dual will give an anomaly which is independent of level matching. Whether this can be realized in a Type II orbifold is not obvious, and we do not attempt to find a realization here.

It is, however, a proof of concept that even for groups as simple as these ones, level matching is a priori not sufficient to produce a consistent orbifold.

\begin{table}[t]
    \centering
    \begin{tblr}{
        width   = \linewidth,
        colspec = {Q[c,m] Q[l,m] X[l,m]},
        hlines, vlines,
        colsep  = 6pt,
        rowsep  = 5pt,
        row{1}  = {font=\bfseries},
    }
    Action & $\Omega^{\mathrm{Spin}}_3(BG)$ & Generators \\

    $r=1+2^{a-c}$
    & $\mathbb Z_{2^{b+1}} \oplus \mathbb Z_2
       \oplus \mathbb Z_{2^{a-c+1}} \oplus \mathbb Z_2^{\oplus 2}
       \oplus \mathbb Z_{2^{\min(a,b)-c}}$
    & $L[y]$, $\omega[y]$, $L[x]$, $\omega[x]$, $M$, $L[xy]$\\

    $r=-1+2^{a-c}$
    & $\mathbb Z_{2^{b+1}} \oplus \mathbb Z_2
       \oplus \mathbb Z_{2^{a-c+1}} \oplus \mathbb Z_2
       \oplus \mathbb Z_{2^{\min(1,b-c)}}$
    & $L[y]$, $\omega[y]$, $L[x]$, $M$, $L[xy]$\\

    $r=-1,\ b=1$
    & $\mathbb Z_8 \oplus \mathbb Z_{2^{a+1}} \oplus \mathbb Z_8$
    & $L[y]$, $L[x]$, $L[xy]$ \\
    \end{tblr}

    \vspace{4pt}
    \caption{Degree-three spin bordism of the nonabelian groups
    $G=\mathbb Z_{2^a}\rtimes_r\mathbb Z_{2^b}$.
    In the first two rows, when $b=1$, the initial
    $\mathbb Z_{2^{b+1}}\oplus\mathbb Z_2$ is replaced by a single
    $\mathbb Z_8$ generated by $L[y]$.
    The range is $1\le c\le\min(a-2,b)$, with $c=0$ also allowed
    on the second row. The last row applies
    when $(b,c)=(1,0)$. In the second row, when $b=c$, omit $L[xy]$ and the
    corresponding formal $\mathbb Z_1$ factor, which is trivial.}
    \label{tab:spin-bordism-metacyclic-two}
\end{table}

\subsection{Example: Dihedral groups}

The previous two examples give us all the tools to quickly compute
\begin{equation}
    \Omega^\Spin_3(BD_{2n})
\end{equation}
for any $n$. Here the dihedral group $D_{2n}$ of order $2n$ is defined by its presentation as
\begin{equation}
    D_{2n} = \Z_n \rtimes \Z_2 = \langle x,y \, \big{|} \, x^n = y^2 = 1, yxy^{-1} = x^{-1} \rangle
\end{equation}
For $n$ odd the result is particularly simple, since the two factors have coprime order, and we can write
\begin{equation}
    \Omega^\Spin_3(BD_{2n})\bigg{|}_\text{$n$ odd} \simeq \Omega^\Spin_3(B\Z_{n})_{(\Z_2)} \oplus \Omega^\Spin_3(B\Z_2) \simeq \Z_n \oplus \Z_8
\end{equation}
recovering the result of \cite{Davighi:2022icj}. Taking coinvariants does not do anything on $\Omega^\Spin_3(B\Z_n)\simeq H_3(B\Z_n)$ since $\langle y \rangle \simeq \Z_2$ acts as multiplication by $r^2=1$ in the language of the previous Section.

For $n$ even, write it as
\begin{equation}
    n = m2^a, \qquad \text{ $m\,$ odd}
\end{equation}

And rewrite the semidirect product structure of $D_{2n}$ as
\begin{equation}
    D_{2n} = \langle x^{2^a} \rangle \rtimes \langle x^m,y \rangle \simeq \Z_m \rtimes (\Z_{2^a} \rtimes \Z_2)= \Z_m \rtimes D_{2^{a+1}}
\end{equation}
Now again the two factors have coprime order, so we can write
\begin{equation}
    \Omega^\Spin_3(BD_{2n})\bigg{|}_\text{$n=m2^a$} \simeq \Omega^\Spin_3(B\Z_{m})_{D_{2^{a+1}}} \oplus \Omega^\Spin_3(BD_{2^{a+1}}) \simeq \Z_m \oplus \Z_{2^{a+1}} \oplus \Z_8^{\oplus 2}
\end{equation}
Here we again use that taking coinvariants is trivial, since $y$ acts as inversion as before, and $x^m$ commutes with $x^{2^a}$. For the second summand we can use the result of \cite{Davighi:2022icj} or that of \hyperref[sec:p=2]{Section 4.1.2} with $a$ generic, $b=1,r=-1$. By the result of the same Section, the generators are all lens spaces, with holonomies turned on for $x,y$ and $xy$
\begin{equation}
    \Omega^\Spin_3(BD_{2^{a+1}m}) \simeq \Z_{2^{a+1}m} \oplus \Z_8^{\oplus 2} = \langle L^3_{2^{a}m}[x],\RP^3[y],\RP^3[xy]\, \rangle
\end{equation}

Since it is fully generated by cyclic subgroups, we conclude that level matching is enough to guarantee anomaly freedom of any $D_{2n}$ orbifold.

\subsection{Example: Odd dicyclic groups}

The same tools can be applied to odd dicyclic groups, for which a presentation is

\begin{equation}
    Dic_{4n} = \Z_n \rtimes \Z_4 = \langle x,y \, \big{|} \, x^n = y^4 = 1, yxy^{-1} = x^{-1} \rangle, \quad n \,\text{ odd}
\end{equation}
Since the two factors are coprime, we write
\begin{equation}
    \Omega^\Spin_3(BDic_{4n}) \simeq \Omega^\Spin_3(B\Z_{n})_{(\Z_4)} \oplus \Omega^\Spin_3(B\Z_4) \simeq \Z_n \oplus \Z_8 \oplus \Z_2
\end{equation}
where the last equality holds since taking coinvariants is trivial for exactly the same reason as the dihedral case. 

For orbifolds by these groups, level matching is again automatically enough.

\section{A genuinely non-abelian higher-loop \texorpdfstring{$Q_8$}{Q8}anomaly} \label{sec:Q8_example}

For generic finite non-abelian groups, not satisfying any of the conditions of \hyperref[sec:semidirect]{Section 4}, one can get genuinely non-abelian anomalies, which are not detected by a failure of level matching.

In this Section we present a toroidal orbifold which has such an anomaly. In fact our example has a stronger property: the anomaly cannot be detected by the one-loop partition function. This phenomenon was already explored in \cite{Yu:2021kzr}, where a Wess-Zumino-Witten model with $Q_8$ symmetry was shown to have an anomaly which is not detected at genus one. Going further back, it was pointed out in \cite{Freed:1987qk} that some $Q_8$ representations can have non-zero first fractional Pontryagin class $\frac{1}{2}p_1(\rho)$ (which, as remarked earlier, is an $\eta$-invariant in our language) abstractly, but its computation on every mapping torus at genus one vanishes.
In the same paper, it is pointed out that the anomaly at higher loops for such a representation can at most be valued in a $\Z_2$ subgroup of the (dual of the) relevant bordism group $\Omega_3^\Spin(BQ_8)$. This Section provides precisely an example of such an order 2 anomaly.

The quaternionic group $Q_8$ is the smallest non-abelian group which cannot be written as a genuine semidirect product, evading all the results of \hyperref[sec:semidirect]{Section 4}.

It is composed of 8 elements, and a canonical presentation can be given as
\begin{equation} \label{eq:Q8_presentation}
    Q_8 = \langle i, j, k \mid i^2 = j^2 = k^2 = ijk \rangle\,.
\end{equation}
Which is of course the algebra satisfied by the generators of the unit quaternions, hence the name.

The relevant bordism group is known \cite{Botvinnik:1995}:
\begin{equation}
    \Omega_3^\Spin(BQ_8) \simeq \Z_8 \oplus \Z_4^{\oplus 2} \,,
\end{equation}
 and so are the relevant $\eta$-invariants detecting each generator.
 
 To describe them we need the representation theory of $Q_8$. There are three non-trivial one-dimensional representations. We denote them by the element they represent trivially:
 \begin{equation}
    \begin{aligned}
        \rho_i(i) &= 1,& \quad \rho_i(j) &= -1,& \quad \rho_i(k) &= -1, \\
        \rho_j(i) &= -1,& \quad \rho_j(j) &= 1, &\quad \rho_j(k) &= -1, \\
        \rho_k(i) &= -1,& \quad \rho_k(j) &= -1,& \quad \rho_k(k) &= 1.
    \end{aligned}
\end{equation}
Then there is one two-dimensional faithful representation, we denote it $\tau$, defined by
\begin{equation}\label{eq:taurep}
    \tau(i) = \begin{pmatrix} i & 0 \\ 0 & -i \end{pmatrix}, \quad \tau(j) = \begin{pmatrix} 0 & 1 \\ -1 & 0 \end{pmatrix}, \quad \tau(k) = \begin{pmatrix} 0 & i \\ i & 0 \end{pmatrix}.
\end{equation}

The bordism generators can be taken as follows.
As before, let $L^3_4[g]$ be a lens space with holonomy turned on for the element $g$.
Then the $\Z_4 \oplus \Z_4$ factor is generated by any two of
\begin{equation}
    \langle L_4^3[i],L_4^3[j],L_4^3[k] \rangle
\end{equation}
The $\eta$-invariants that detect them are
\begin{equation}
    \begin{aligned}
        \widetilde{\eta}(\tau,L_4^3[i]) &= \widetilde{\eta}(\tau,L_4^3[j]) = \widetilde{\eta}(\tau,L_4^3[k]) = \frac{3}{4} \\
        \widetilde{\eta}(\rho_g,L_4^3[h]) &= \frac{1}{2}(1-\delta_{g,h}) \quad \text{ for } g,h \in \{i,j,k\}
    \end{aligned}
\end{equation}
The order 8 generator is given by a spherical space form \cite{Gilkey_book}
\begin{equation}\label{eq:sphericalQ8}
    X_{Q_8}:=S^3/\tau(Q_8)
\end{equation}

The corresponding  $\eta$-invariants for each irreducible representation are obtained by using \eqref{eq:etaInvariants} and appeared already in \cite{Botvinnik:1995}:
\begin{equation}
    \begin{aligned}
        \widetilde{\eta}(\rho_i,X_{Q_8}) = \widetilde{\eta}(\rho_j,X_{Q_8})&= \widetilde{\eta}(\rho_k,X_{Q_8})=\frac{1}{2}\,, \\
        \widetilde{\eta}(\tau,X_{Q_8}) &= -\frac{7}{8}\,.
    \end{aligned}
\end{equation}

We will build an explicit Type II $T^6/Q_8$ asymmetric orbifold that is fully level matched, is anomaly free on all genus 1 mapping tori, but nonetheless has a global anomaly.

Let us note that in \cite{Yu:2021kzr} a theory with these properties was built as a Wess-Zumino-Witten model. The example we present here is a toroidal realization of the same phenomenon.

Consider a square $T^6$, with all radii at the self-dual value. The Narain lattice is
\begin{equation}
    \Gamma^{6,6} = \left\{ \left(\frac{k+w}{\sqrt{2}},\frac{k-w}{\sqrt{2}} \right)\,\,\,\Big{|}\,\,\, k,w \in \Z^6 \right\}
\end{equation}

The two generators of $Q_8$ will act symmetrically at the point group level, and asymmetrically only with their shift vectors. Since we showed in \hyperref[sec:pointgroupTII]{Section 3.1} that the point group is never anomalous even at higher loops, this is naturally the minimal choice to obtain a non-trivial example.

Define the order 2 rotation action $\theta$ on the coordinates $X^\mu$ of $T^6$ by
\begin{equation}
    \theta(X^1,X^2,X^3,X^4,X^5,X^6) = (X^2,X^1,X^4,X^3,-X^5,-X^6)
\end{equation}
and two order 4 shift vectors as 
\begin{equation}
    \begin{aligned}
        v_1 &= \frac{\sqrt{2}}{4}(1,-1,1,-1,0,0) \\
        v_2 &= \frac{\sqrt{2}}{4}(1,1,1,1,0,0)
    \end{aligned}
\end{equation}

Then we define the two generators as acting as 
\begin{equation}
    \begin{aligned}
        i: (X_L,X_R) &\mapsto (X_L+v_1, X_R) \\
        j: (X_L,X_R) &\mapsto (\theta X_L+v_2,\theta X_R)
    \end{aligned}
\end{equation}
One can directly check that both elements are of order four, and that they satisfy the relations in \eqref{eq:Q8_presentation} up to $\Gamma^{6,6}$ vectors. Furthermore $w_2(\theta)= 0$ since $\theta$ has four eigenvalues $-1$.

Level matching is satisfied on all cyclic groups. Let us show this. Since the rotation action is symmetric, there is nothing to check there, and we can focus on shifts, which are all left moving.

Then consider the shift associated respectively with $i$, $j$, $k$, projected on the invariant subspace of the associated twist:
\begin{equation}
    (v_1^*)^2 = \frac{1}{2}, \qquad v_2^2 = \frac{1}{2},\qquad (v_1^*+v_2^*)^2 = \frac{1}{2}
\end{equation}

This shows that no cyclic subgroup can detect the anomaly. If we find one, it is a purely non-abelian phenomenon.

Before computing the anomaly theory directly, let us check for modular invariance as outlined in \hyperref[sec:as_orbifolds]{Section 2} with the methods of \cite{Freed:1987qk}.

For $Q_8$ this is particularly simple: the only non-trivial conjugation action is given by 
\begin{equation} \label{eq:Q8_only_conj}
    i \longmapsto j \,i \,j^{-1} = i^{-1}
\end{equation}
plus equivalent relations obtained by permuting $i,j,k$. Recall we are interested in conjugations that send a pair $(g,h)$ to another pair in its modular orbit:
\begin{equation}
    (g,h)\longmapsto(g^ah^b,g^ch^d),\qquad A = \begin{pmatrix} a & b \\ c & d \end{pmatrix} \in SL(2;\Z)
\end{equation}
As remarked already in \cite{Freed:1987qk}, it is straightforward to use \eqref{eq:Q8_only_conj} to check that all such conjugation actions can be represented by 
\begin{equation}
    A = \pm \begin{pmatrix} 1 & 0 \\ 0 & 1 \end{pmatrix} 
\end{equation}
Plugging a matrix proportional to the identity in formulae (3.3)-(3.4) of \cite{Freed:1987qk} always gives a trivial phase for a level matched twist. This shows that there can be no anomaly in the one-loop partition function.

We will now see that the anomaly theory \eqref{eq:anomalyTHshift} evaluates non-trivially on the spherical space form $X:=X_{Q_8}$ defined in \eqref{eq:sphericalQ8}. To do so, we need to be a bit more precise in the definition of the anomaly theory, taking into account one subtlety we had ignored in the cyclic case. One can evaluate \eqref{eq:anomalyTHshift} on a background with a non-trivial holonomy of a point group rotation. This rotation naturally acts on shifts, and therefore the differential character describing them takes values in a local coefficient system with the same holonomy.

Let us first write \eqref{eq:anomalyTHshift} in a convenient basis, following the example in \hyperref[sec:circle_example]{Section 3.2.1}. Since we are on a square $T^6$, the Narain lattice $\Gamma^{6,6}$ is given by 6 copies of that of a circle compactification, so we can write in the momentum-winding basis
\begin{equation} \label{eq:anomaly_squareT6}
    \mathcal{A}_B[\check{A}_k^i,\check{A}_w^i] = \int_{X} \sum_{i=1}^6 \check{A}^i_k * \check{A}^i_w
\end{equation}
Our shifts do not act on the last two coordinates, so we will ignore them from now on since they will not contribute to the anomaly. Furthermore, we are dealing with purely left moving shifts, for which the winding and momentum components are the same. To simplify even more, note that the action on $(X^1,X^2)$ is the same as that on $(X^3,X^4)$. Their anomalies are thus the same.

Taking $\check{a} = \check{a}_L$ to be a left moving shift on the first two coordinates, the full anomaly we need to compute is then
\begin{equation}\label{eq:anomaly_T6_simplified}
    \mathcal{A}_B[\check{a}^i] = 2\int_{X} \sum_{i=1}^2 \check{a}^i * \check{a}^i
\end{equation}
Now let us describe the local coefficient system in which $\check{a}^i$ lives more precisely. It has two components, so as a $\Z$-module it is just $\Z^2$.

Around the cycle associated to $i \in Q_8$, the holonomy is trivial, and so is the action on $\Z^2$. Around the cycle associated to $j$, there is a $\Z_2$ swap action
\begin{equation}
    j:\binom{a}{b} \longmapsto \begin{pmatrix}
        b\\a
    \end{pmatrix} = \begin{pmatrix} 0 & 1 \\ 1 & 0 \end{pmatrix} \begin{pmatrix}
        a\\b 
    \end{pmatrix} =: \Theta_j \begin{pmatrix}
        a\\b 
    \end{pmatrix}
\end{equation}
In analogy, define $\Theta_i$ to be the identity matrix on $\Z^2$.
With these two generators we have defined a map
\begin{equation}
    \begin{aligned}
         \Theta: Q_8 &\longrightarrow \text{Aut}(\Z^2)\\
                g &\longmapsto \Theta_g
    \end{aligned}
\end{equation}
Then the background we want to evaluate the anomaly theory on is defined by
\begin{equation}\label{eq:our_background}
    \begin{aligned}
        &a(i) = \begin{pmatrix}
        1/4\\-1/4 
    \end{pmatrix}, \qquad a(j) = \begin{pmatrix}
        1/4\\1/4 
    \end{pmatrix},\\
    &a(gh) = a(g) + \Theta_ga(h) \quad \text{ for } g,h \in Q_8
    \end{aligned}
\end{equation}
This defines a class in cohomology twisted by $\Theta$, which is equivalently a flat differential cocycle valued in the associated local system:
\begin{equation} \label{eq:twisted_bockstein}
    a \in H^1(X;T^2_\Theta) \simeq \check{H}^2_\text{flat}(X;\Z^2_\Theta),  \quad \text{ where } T^2 = \R^2/\Z^2
\end{equation}

We can use the formulae of \cite{tomoda2008remarks} (which we explain in more detail in \hyperref[app:Q8_localcoeffs]{Appendix A.2.2}) to compute the cohomology induced by the twist $\Theta$. Explicitly in degree 2 it is 
\begin{equation} \label{eq:our_twisted_coeffs}
H^2(X_{Q_8}; \Z^2_\Theta) =
\frac{\left\{ (u,v) \in \Z^2 \oplus \Z^2 : (\Theta_i - 1)u + (1 - \Theta_i \Theta_j)v = 0 \right\}}
{\left\{ \begin{pmatrix}
(1 + \Theta_i)u - (1 + \Theta_j)v \\
(1 + \Theta_i \Theta_j)u + (\Theta_i - 1)v
\end{pmatrix}\right\}}.
\end{equation}
For our choice of $\Theta_i$ and $\Theta_j$, the numerator of \eqref{eq:our_twisted_coeffs} is given by arbitrary $u=(a,b)$, and $v$ of the form $(m,m)$. This defines an isomorphism to $\Z^3$ with coordinates $(a,b,m)$. In terms of these, the denominator is generated by the three vectors
\begin{equation}
    \langle (2,0,1),(0,2,1),(-1,-1,0) \rangle
\end{equation}
The full result is then
\begin{equation}
    H^2(X_{Q_8}; \Z^2_\Theta)\simeq \frac{\Z^3}{\langle (2,0,1),(0,2,1),(-1,-1,0) \rangle} \simeq  \Z_4
\end{equation}
with the last isomorphism given by  
\begin{equation}\label{eq:last_iso}
    (a,b,m)\longmapsto a-b-2m \quad \text{ mod 4}
\end{equation}

Now, what is our background \eqref{eq:our_background} in this language? First, the characteristic class $n\in H^2(X;\Z^2_\Theta)$ appearing in the isomorphism \eqref{eq:twisted_bockstein} is obtained from $a\in H^1(X;T^2_\Theta)$ by a Bockstein homomorphism, so we compute 
\begin{equation}
    n = d_1\left(a(i),a(j)\right) = \left((0,-1),(0,0) \right)
\end{equation}
where $d_1$ is the differential in the twisted cochain complex, defined in \hyperref[app:Q8_localcoeffs]{Appendix A.2.2}.
Under \eqref{eq:last_iso} this maps to the generator $1\in \Z_4$, which already signals that the anomaly will not be trivial. In fact, the value of any non-degenerate self pairing on $\Z_4$ has to be $\pm1/4$ on its generator. With our conventions, in this case it is the usual torsion pairing:
\begin{equation}
    \begin{aligned}
        \ell:\Z_4 \times \Z_4 &\longrightarrow \R/\Z \\
        \ell(x,y) &= \frac{xy}{4} \quad \text{ mod 1}
    \end{aligned}
\end{equation}
which evaluates on the generator to $1/4$ mod 1. For the justification of this equivalence, see the discussion about pairing on twisted cocycles in \hyperref[app:cohomologies]{Appendix A}. 

We are finally ready to compute the anomaly of our toroidal orbifold on $X_{Q_8}$. Recall that we have reduced the full anomaly \eqref{eq:anomaly_squareT6} to a simplified expression \eqref{eq:anomaly_T6_simplified}, given as two identical contributions of a twisted coefficient system $\Z_\Theta^2$, whose self-pairing we have just computed to be $1/4$.

The full anomaly is therefore:
\begin{equation}
    \mathcal{A}_B[X_{Q_8}] = 2\left( \frac{1}{4}\right) = \frac{1}{2} \quad \text{ mod 1}
\end{equation}
which is non-zero.

Let us note that this is the only non-zero result we could have found in the first place. An equivalent statement to the one-loop phase calculation we performed earlier is that the bordism invariant represented by the cohomology class $\frac{1}{2}p_1$ of \cite{Freed:1987qk} vanishes on all mapping tori at one-loop. It was already remarked in the same reference \cite{Freed:1987qk} that in such a situation, the anomaly on a mapping torus for a higher genus Riemann surface could at most be of order 2, in agreement with the more abstract analysis of \cite{Yu:2021kzr}. The calculation we performed on the bordism generator, together with the argument of \hyperref[sec:gen_mapping_tori]{Section 3.5}, shows that this order 2 anomaly is indeed realized on some higher genus mapping torus.

\section{Conclusions} \label{sec:conclusions}

In this work we have analyzed consistency conditions of general Type II asymmetric orbifolds from the point of view of Dai-Freed anomalies. We have recovered old sufficient conditions from the literature, and shown that rephrasing them in this language makes them necessary conditions as well.

Furthermore, leveraging that point group anomalies vanish, we have described the anomaly theory induced by shifts of the coordinate bosons, and computed it explicitly for cyclic groups $\Z_N$, and for a specific anomalous $Q_8$ orbifold. The example in particular shows that there are anomalous phases which cannot be detected in the orbifold 1-loop partition function, as previously explored in \cite{Yu:2021kzr}.

Of course this loop counting is limited to the analysis of the partition function. It is known that crossing symmetry of the four-point functions on the sphere, and modular covariance of the torus one-point functions are enough to give a consistent CFT \cite{Moore:1988qv} on all Riemann surfaces.  Therefore one of these two properties must fail in the example of \hyperref[sec:Q8_example]{Section 5}. It would be interesting to explore which correlator is ill-defined in such a theory.

A clear future direction would be systematically applying the considerations of this paper to heterotic orbifolds. There one can consider explicitly chiral actions on the fermions and on the internal $T^{16}$ bosons. The cyclic case was explored recently in \cite{Cheng:2026abk}, but with the tools of this paper it is straightforward to recover the group cohomology condition
\begin{equation}
    \frac{1}{2}p_1(\rho_B) = \frac{1}{2}p_1(\rho_\text{gauge})
\end{equation}
of \cite{Freed:1987qk} relating the action on the left moving superstring degrees of freedom, and the right moving internal gauge sector, by again interpreting these classes as bordism invariants computed by $\eta$-invariants. We leave a systematization of this statement to future work.

Lastly, with more sophisticated tools one could generalize the analysis of \hyperref[sec:semidirect]{Section 4} to more general finite non-abelian groups, working directly at the level of cobordism invariants rather than cobordism itself, along the lines of \cite{Grigoletto:2021zyv}.

\section*{Acknowledgments}

I would like to thank Ivano Basile, Markus Dierigl and Miguel Montero for valuable discussions, and in particular Markus Dierigl and Miguel Montero for comments on the draft. I also want to thank Bernardo Fraiman and Vittorio Larotonda for collaboration on related projects from which the idea for this one was born.
I acknowledge the use of ChatGPT Astra for assistance in calculations and proofs. Every statement has been independently checked, and I assume full responsibility for the content of the manuscript.

The author's work is supported by the FPI grant PRE2022-102286 from Spanish National Research Agency from the Ministry of Science and Innovation. This publication has been funded within the framework of the R\&D\&I Projects PID2024-156043NB-I00 and CEX2025-001574-S, funded by MICIU/AEI/10.13039/501100011033. The research presented in this publication falls within the research line Strings and Quantum Gravity.

\appendix

\section{Differential cohomology, local coefficients} \label{app:cohomologies}

We review here some basic definitions about differential cohomology, and generally cohomology with coefficients in a local system. Since in the main text we end up using only a few properties, we collect here only basic definitions and formulae. For more detailed expositions see e.g. \cite{Hsieh:2020jpj} and Chapter 5 of \cite{Davis:2001woh}.
\subsection{Differential cohomology}

The full information about an abelian gauge bundle is given by its curvature $F$, a closed differential 2-form, and its holonomy $\chi$ around non-trivial cycles. A convenient way to package this, which also cleanly allows for generalization to higher $p$-form bundles, is as a differential character 

\begin{equation}
    \check{A} = (N,A,F) \in \check{H}^{p+1}(X)
\end{equation}
Here $F \in \Omega^{p+1}(X)$ is a smooth differential $(p+1)$-form, representing the curvature of the $U(1)$ bundle, $A\in C^p(X;\R)$ is a cochain representing the holonomy. Around contractible cycles $\gamma = \partial \mathcal{M}$, it is constrained as 
\begin{equation}
    \exp\left(2 \pi i \int_\gamma A\right) = \exp \left( 2 \pi i \int_\mathcal{M}F\right)
\end{equation}
Lastly, $N \in H^{p+1}(X;\Z)$ is an integral cohomology class parametrizing the failure of $A$ to be representable as a differential $p$-form:
\begin{equation}
    \delta A = F-N\,,
\end{equation}
and therefore contains information about the global properties of the bundle.

In this language, a chiral boson in two dimensions is represented as a 0-form differential character, $\phi \in \check{H}^1(X)$. In the anomaly theory, we move one dimension up to $d=3$, and represent the chiral scalar as a boundary mode of a $1$-form field, following \cite{Hsieh:2020jpj}. So even though we present the following in general, we will mostly need to do computations only in the $p=1$, $d=3$ case.

Since we deal with discrete symmetries in the main text, we are mostly interested in flat bundles, for which $F=0$. Then the only information is the holonomy, and there is in fact an isomorphism
\begin{equation}
    \check{H}^{p+1}_\text{flat}(X) \simeq H^p(X;U(1))
\end{equation}
There is a natural $U(1)$-valued pairing in differential cohomology on a $d$-dimensional manifold $X$:
\begin{equation} \label{eq:diffcohopairing}
    \begin{aligned}
        \check{H}^{p+1}(X)\times \check{H}^{d-p}(X) &\longrightarrow U(1) \\
        (\check{A},\check{B}) &\longmapsto \int_X \check{A} * \check{B}
    \end{aligned}
\end{equation}
This is a well-defined perfect pairing for generic differential characters, but we are only interested in the case where both $\check{A}$ and $\check{B}$ are flat. In this case, the pairing \eqref{eq:diffcohopairing} reduces to the standard torsion (sometimes called linking) pairing $\ell$ in cohomology. In fact it can be shown that $\check{A}*\check{B}$ only depends on the characteristic classes $N_A$ and $N_B$, and \eqref{eq:diffcohopairing} is
\begin{equation}
    \begin{aligned}
        H^{p+1}(X;\Z)\times H^{d-p}(X;\Z) &\longrightarrow U(1) \\
        (N_A,N_B) &\longmapsto \ell(N_A,N_B)
    \end{aligned}
\end{equation}
which on a lens space reduces to the formula \eqref{eq:lensspacepairing} that we use in the main text.

\subsection{Cohomology with local coefficients}

When considering any cohomology theory $H^*(X)$, one has to make a choice of coefficients. The standard case is to take an abelian group $A$, common choices are for example $A= \R,\Z,\Z_N$. One can however do something more general, and define cohomology valued in an $A$-bundle over $X$. This is usually called cohomology with local coefficients, or twisted coefficients.

We review here the basic definitions, then we specialize to computing explicitly on lens spaces and spherical space forms, since that is the case of interest in the main text. For the basic review, we follow Chapter 5 of \cite{Davis:2001woh}.

Firstly, given a group $G$, the group ring $\Z G$ is defined as the set of linear combinations over $\Z$ of $G$-elements, with ring operations
\begin{equation}
    \begin{aligned}
        \sum_i n_i g_i + \sum_i m_i g_i = \sum_i(n_i+m_i)g_i \\
        \left(\sum_i n_i g_i\right)\left(\sum_i m_i g_i\right) = \sum_{i,j}(n_i m_j) (g_i g_j)
    \end{aligned}
\end{equation}
Now let $A$ be an abelian group and consider a representation $\rho:G \rightarrow \text{Aut}(A)$. This gives $A$ the structure of a left $\Z G$-module, by extending the representation $\rho$ linearly over $\Z$.

Consider now a topological manifold $X$, and from now on let $G = \pi := \pi_1(X)$ its fundamental group. Also from now on denote as $\widetilde{X}$ the universal cover of $X$.

For any $A$ and representation $\rho$ as above, we can build the chain complexes of $\Z\pi$-modules
\begin{align}
    \label{eq:localhomo}
    C_*(X;A_\rho) &= C_*(\widetilde{X}) \otimes_{\Z\pi} A \\
        C^*(X;A_\rho) &= \text{Hom}_{\Z\pi}(C_*(\widetilde{X}),A) \label{eq:localcoho}
\end{align}
Taking homology of these complexes gives respectively the homology and the cohomology of $X$ with coefficients in the local system $A$.
\begin{equation}
     H_*(X;A_\rho), \qquad H^*(X;A_\rho).
\end{equation}
Note that the information about the representation $\rho$ is important in this definition, since it determines the structure of $A$ as a $\Z \pi$-module, so we include it in the notation. One can also give an equivalent definition in terms of a fiber bundle on $X$ \cite{Davis:2001woh} whose holonomy is determined by $\rho:\pi_1(X)\rightarrow \text{Aut}(A)$.

We are interested in using a generalization of the torsion pairing in cohomology for a general coefficient system $A_\rho$. In order to do so, one generally needs to define the dual module (see e.g. Section 2.4 of \cite{Hsieh:2020jpj} for a quick discussion)
\begin{equation}
    A^\vee = \Hom(A,\Z)
\end{equation}
equipped with the natural representation adjoint to $\rho$:
\begin{equation}
    \rho^\vee(g) = \rho(g^{-1})^T
\end{equation}
Then on a 3-manifold $X$ one can naturally define a perfect pairing
\begin{equation}
    \ell_A: \text{Tors}\,H^2(X;A_\rho) \times \text{Tors} \, H^2(X;A_\rho^\vee) \rightarrow \Q/\Z
\end{equation}
by tensoring the usual torsion pairing with the natural evaluation map $A \otimes A^\vee \rightarrow \Z$. We will spell this out shortly in the case where we have a bilinear pairing on $A$ itself.

In fact, in practice, we are interested in coefficient modules $A$ which come equipped with a symmetric, integral, bilinear pairing $g$. For us this is the metric of the Narain lattice $\Gamma^{d,d}$. Suppose that the action of $\rho$ preserves this inner product, i.e.
\begin{equation}
    g\left(\rho(h)a,\rho(h)b \right) = g(a,b) \qquad \forall h\in G, \forall a,b \in A   
\end{equation}

This is again guaranteed for us since we always act on the space underlying the lattice with $SO(8)_L\times SO(8)_R$.
Then one has an isomorphism of coefficient modules given by
\begin{equation}
    \begin{aligned}
        A_\rho &\longrightarrow A^\vee_\rho \\
        a &\longmapsto g(a,\cdot)
    \end{aligned}
\end{equation}
In this situation, the torsion pairing can be explicitly spelled out as follows. Let $x,y \in H^2(X;A_\rho)$ be torsion. Let $A$ be a torsion-free $\Z$-module. Then there is an exact sequence of coefficient modules 
\begin{equation}\label{eq:sequence_A_modules}
    0 \rightarrow A \rightarrow A \otimes \Q \rightarrow (A \otimes \Q)/A \rightarrow 0
\end{equation}
which induces a long exact sequence in cohomology as usual. Since $x$ is torsion, we can choose
\begin{equation}
    x = \beta(b)
\end{equation}
where $b \in H^1(X;(A \otimes \Q)/A)$ and $\beta$ is the Bockstein homomorphism associated with the sequence \eqref{eq:sequence_A_modules}. Then the pairing is just
\begin{equation} \label{eq:general_torsion_pairing}
    \ell_A(x,y) = \int_X b \cup_g y  
\end{equation}
where the cup product is tensored with $g$.
By construction, if $x$ is torsion of order $N$, then $b = [\frac{1}{N}a]$ for some $A$-valued cochain $a\in C^1(X;A)$. Expressing \eqref{eq:general_torsion_pairing} in terms of $a$ instead of $b$ recovers the more familiar expression with a prefactor $\frac{1}{N}$, which we mostly use in the main text.

\subsubsection{Lens spaces}\label{app:lens_space_localcoeffs}
To compute cohomology with twisted coefficients on lens spaces, it is convenient to use their structure as CW complexes, together with the usual isomorphisms of cellular cohomology and singular cohomology.
Choose a CW structure for $X$, and denote the cellular complex of $X$
\begin{equation}
    \mathcal{C}_*(X)
\end{equation}
The universal cover $\widetilde{X}$ inherits a CW structure from $X$ with cells the connected components of the preimages of cells of $X$ under the cover. Deck transformations act on these cells, so the action of $\pi$ on $\widetilde{X}$ gives the cell complex $\mathcal{C}_*(\widetilde{X})$ the structure of a complex of $\Z\pi$-modules. A basis of $\mathcal{C}_p(\widetilde{X})$ as a $\Z\pi$-module is given by choosing a lift of all elements in a basis of $\mathcal{C}_p(X)$ as a $\Z$-module.

For a 3-dimensional lens space $X =L^3_N$, there is a convenient CW structure given by one cell in each dimension:
\begin{equation}
    L^{3}_N = e_0 \cup e_1 \cup e_2 \cup e_3
\end{equation}
The fundamental group of $L^3_N$ is cyclic, $\pi_1(L^3_N)\simeq \Z_N$, so the group ring is
\begin{equation}\label{eq:zkgroupring}
    \Z[\Z_N] \simeq \Z[t]/(t^N-1)
\end{equation}

The universal cover of $L^3_N$ is of course the 3-sphere $S^3$, which therefore inherits a CW structure. In particular, each cell $e_p$ gets lifted to $N$ distinct cells $e^i_p$. 
The boundary map of this CW complex is known \cite{MR1867354} and differs in even and odd dimension:
\begin{equation}\label{eq:cell_maps}
    \begin{aligned}
        \partial e_{2p+1}^i = e_{2p}^{i}-e_{2p}^{i+1}\\
        \partial e_{2p}^i = \sum_{j=1}^N e_{2p-1}^j
    \end{aligned}
\end{equation}
Then the $\Z[\Z_N]$ structure of this cellular complex of $S^3$ is
\begin{equation} \label{eq:cellularcomplexS3}
    0\rightarrow \Z[\Z_N] \xrightarrow[]{1-t} \Z[\Z_N] \xrightarrow[]{1+t+...+t^{N-1}} \Z[\Z_N] \xrightarrow[]{1-t} \Z[\Z_N] \rightarrow 0
\end{equation}

The element $1 + t +...+t^{N-1} = \sum_{g\in\Z_N}g$ is usually called the norm element in the group $G = \Z_N$, and can be defined for any finite group. Therefore from now on we denote
\begin{equation}\label{eq:def_norm}
    \mathcal{N}_G(\rho) = \sum_{g \in G}\rho(g)
\end{equation}

For a given action $\rho:\Z_N\rightarrow \text{Aut}(A)$, denote $T=\rho(t)$ for $t$ a generator of $\Z_N$. Then to compute cohomology we explicitly write the dual complex \eqref{eq:localcoho} as

\begin{equation}
    0\leftarrow A \xleftarrow[]{1-T} A \xleftarrow[]{\mathcal{N}(T)} A \xleftarrow[]{1-T} A \leftarrow 0
\end{equation}
From which cohomology is explicitly computed as
\begin{equation}\label{eq:lenscoho}
    \begin{aligned}
        H^0(L^{3}_N;A_\rho) &= \text{ker}(1-T) \\
        H^{1}(L^{3}_N;A_\rho) &= \frac{\text{ker}(\mathcal{N}(T))}{\text{Im}(1-T)} \\
        H^{2}(L^{3}_N;A_\rho) &= \frac{\text{ker}(1-T)}{\text{Im}(\mathcal{N}(T))} \\
        H^{3}(L^{3}_N;A_\rho) &= \frac{A}{\I(1-T)}
    \end{aligned}
\end{equation}

\subsubsection{Spherical space form \texorpdfstring{$S^3/Q_8$}{S3/Q8}}\label{app:Q8_localcoeffs}

We can also compute cohomology with twisted coefficients on the spherical space form $X = S^3/Q_8$, which we will need to compute anomalies on, as it is a generator of $\Omega^\Spin_3(BQ_8)$.

In order to do so, we note that the computation of \hyperref[app:lens_space_localcoeffs]{Appendix A.2.1} could easily have been extended to a lens space $L^{2n+1}_N$ of any dimension, since \eqref{eq:cell_maps} holds, and therefore the sequence \eqref{eq:cellularcomplexS3} can be extended to describe a cellular complex for $S^{2n+1}$. The cohomology \eqref{eq:lenscoho} then repeats with periodicity 2. In particular, it can be extended to compute the cohomology of the classifying space $B\Z_N$, which can be represented as an infinite dimensional lens space $L^\infty_N$.

We want to use a similar reasoning here. $Q_8$ as a group also has periodic group cohomology, of period 4 \cite{brown1982cohomology}. The cohomology of our space of interest $X_{Q_8}$ agrees with group cohomology up to degree 2. This is because both $X_{Q_8}$ and $BQ_8$ are connected spaces with
\begin{equation}
    \pi_1(X_{Q_8}) = \pi_1(BQ_8)= Q_8, \qquad \pi_2(X_{Q_8}) = \pi_2(BQ_8)=0
\end{equation}
One can in fact obtain $BQ_8$ as a limiting process of attaching higher dimensional cells to $X_{Q_8}$ to kill higher homotopy groups. These statements of course hold for $L_N^3$ and $B\Z_N$ in the same way, justifying from another point of view the results of the previous Section.

Summarizing, with every coefficient module $A_\rho$, we have an isomorphism given by inclusion:
\begin{equation}
    H^p(X_{Q_8};A_\rho) \simeq H^p(BQ_8;A_\rho) \qquad \text{ for } p = 1,2
\end{equation}

We can therefore use the results of \cite{tomoda2008remarks}, which compute group cohomology of all generalized quaternion groups $Q_{4n}$ by setting $n=2$ in their formulae. The cohomology is 4-periodic, so we can restrict to the first period. The chain complex \eqref{eq:localcoho} reads
\begin{equation}
    0\leftarrow A \xleftarrow[]{d_2} A \oplus A \xleftarrow[]{d_1} A \oplus A \xleftarrow[]{d_0} A \leftarrow 0
\end{equation}

Denote by $\Theta_i$ and $\Theta_j$ the action of the generators $i,j$ of $Q_8$ on the coefficient system $A$. Then the maps $d_i$ explicitly read \cite{tomoda2008remarks}:
\begin{equation}
    \begin{aligned}
        d_0(a) &= \begin{pmatrix}
            (\Theta_i-1)a \\
            (\Theta_j-1)a
        \end{pmatrix}, \\
        d_1 &= \begin{pmatrix}
            1 + \Theta_i & -(1+\Theta_j) \\
            1 + \Theta_i \Theta_j & \Theta_i-1
        \end{pmatrix},\\
        d_2(a,b) &= (\Theta_i-1)a + (1-\Theta_i \Theta_j)b
    \end{aligned} 
\end{equation}
where we omitted the argument of $d_1 \in \text{End}(A\oplus A)$.

For any coefficient action $\rho$, specified by the automorphisms $\Theta_i, \Theta_j$, one then computes
\begin{equation}
    \begin{aligned}
        H^0(X_{Q_8};A_\rho) &= \ker(d_0)\\
        H^1(X_{Q_8};A_\rho) &= \ker(d_1)/\I(d_0)\\
    H^2(X_{Q_8};A_\rho) &= \ker(d_2)/\I(d_1)
    \end{aligned}
\end{equation}

\section{Stiefel-Whitney classes of representations} \label{app:SWclasses}

Usually characteristic classes are defined as topological invariants associated to fiber bundles. For a finite group $G$, there is a well-defined notion of a characteristic class of an orthogonal representation $G \rightarrow O(d)$, which is built as follows.

From a representation $\rho: G \rightarrow O(d)$ one can naturally build a vector bundle, called the associated bundle, over the classifying space $BG$ as the quotient:
\begin{equation}
    E_{\rho} = EG \times_\rho \R^{d} := (EG \times \R^{d})/ \sim \,,
\end{equation}
where the equivalence is built through the given representation $\rho$ acting on $\R^d$ and the natural free action of $G$ on its universal bundle $EG$:
\begin{equation}
    (e\cdot g ,v ) \sim (e,\rho(g)\cdot v)\,.
\end{equation}
The projection inherited from $EG$ under this quotient turns $E_\rho$ into a flat bundle on $BG$, with fiber $\R^d$ and holonomy given by $\rho(G) \subset O(d)$. This is because the classifying space $BG$ is an Eilenberg-MacLane space $K(G,1)$, so it has $\pi_1(BG)\simeq G$ and all higher homotopy groups vanishing.

In fact the mapping between a representation into $O(d)$ and its associated bundle has an inverse for finite $G$: given a flat bundle over $BG$, its holonomy is by definition a map $G\rightarrow O(d)$, which defines a $\rho$.

Characteristic classes of the representation $\rho$ are then defined as the characteristic classes of its associated bundle $E_\rho$ over $BG$. Cohomology of the classifying space $BG$ is by definition the group cohomology of $G$, so often one writes characteristic classes of representations directly as elements of group cohomology.

What we are interested in are the first and second Stiefel-Whitney classes $w_1(\rho)$ and $w_2(\rho)$. Their interpretation as obstructions to lifting $\rho$ respectively to an $SO(d)$ and $\Spin(d)$ representation follows directly from the definition.
If $w_1(\rho)=0$ the $O(d)$ bundle $E_\rho$ can be lifted to an $SO(d)$ bundle, whose holonomy then defines an $SO(d)$ representation fitting into \eqref{eq:lifting}. The same story holds for $w_2(\rho)$ and lifting $E_\rho$ to a $\Spin(d)$ bundle.

We want to give here another interpretation for $w_2(\rho)$, following \cite{Fraiman:2026irf}. Assume $w_1(\rho)=0$, so that spacetime bosons transform under $\rho_B:G_B\rightarrow SO(d)$. The group $G_F$ acting on spacetime fermions is in general a central extension of $G_B$ by $\Z_2$, fitting in a sequence:

\begin{equation}\label{eq:pullback}
    \begin{tikzcd}
0 \arrow[r] & \mathbb{Z}_2 \arrow[r] \arrow[d, equal] & G_F \arrow[r,"\pi_G"] \arrow[d,"\rho_F"] & G_B \arrow[r] \arrow[d,"\rho_B"] & 0 \\
0 \arrow[r] & \mathbb{Z}_2 \arrow[r] & \text{Spin}(d) \arrow[r, "\pi"] & \text{SO}(d) \arrow[r] & 0
\end{tikzcd}\,.
\end{equation}

We want to prove that $w_2(\rho)$ is the obstruction for the extension to be split, equivalently to $G_F$ being of the form
\begin{equation}
    G_F = G_B \times \Z_2
\end{equation}
To that end, assume $w_2(\rho)=0$. We will now show that the extension is trivial. Let $f:BG_B\rightarrow BSO(d)$ be the map defining $E_\rho$ by pullback. Then we can lift it through
\begin{equation}
    \begin{tikzcd}
        & BSpin(d) \arrow[d, "B\pi"] \\
        BG_B \arrow[r, "f"'] \arrow[ru, "\tilde{f}", dashed] & BSO(d)
    \end{tikzcd}
\end{equation}
where the map $\widetilde{f}$ defines a $\Spin(d)$-bundle $\widetilde{E}_\rho$ on $BG_B$.

The holonomy of the lifted bundle $\widetilde{E}_\rho$ is by construction a representation $\tilde{\rho}:G_B\rightarrow Spin(d)$ such that
\begin{equation}\label{eq:commtriangle}
    \pi \circ \tilde{\rho} = \rho\,.
\end{equation}
Then in the diagram \eqref{eq:pullback} one can add $\tilde{\rho}$ as follows:
\begin{equation}
    \begin{tikzcd}
        0 \arrow[r] & \mathbb{Z}_2 \arrow[r] \arrow[d, equal] & G_F \arrow[r,"\pi_G"] \arrow[d, "\rho_F"'] & G_B \arrow[r] \arrow[d, "\rho"] \arrow[ld, "\tilde{\rho}"] & 0 \\
        0 \arrow[r] & \mathbb{Z}_2 \arrow[r] & Spin(d) \arrow[r, "\pi"'] & SO(d) \arrow[r] & 0
    \end{tikzcd}\,,
\end{equation}
where only the bottom triangle commutes, not the top one.
We can use this diagram to build a section $s:G_B\rightarrow G_F$, thus proving that the extension is split.

Consider an element $g\in G_B$. Its preimage $\pi_G^{-1}(g)$ in $G_F$ consists of two elements $f_1,f_2$ by exactness of the upper sequence. $\rho_F$ is faithful by construction, so the images $\rho_F(f_1)$ and $\rho_F(f_2)$ are different, but they both project into the same $SO(d)$ element $\rho(g)$ by commutativity of the second square. By commutativity \eqref{eq:commtriangle}, exactly one of $\rho_F(f_1)$ and $\rho_F(f_2)$ will coincide with $\tilde{\rho}(g)$, say WLOG that it is $\rho_F(f_1)$. Then define the section $s$ by $s(g)=f_1$. One can straightforwardly show that this is a group homomorphism $G_B\rightarrow G_F$, the unique one such that
\begin{equation}
    \rho_F\circ s = \tilde{\rho}\,.
\end{equation}
Since we have built a section $s:G_B\rightarrow G_F$, we conclude that the extension splits and $G_F \simeq G_B \times \Z_2$.

Conversely, if we were to deal with a non-trivial extension $G_F \neq G_B \times \Z_2$, we can immediately conclude that $w_2(\rho)\neq 0$.

\section{Calculations of Bordism Groups} \label{sec:calculations}

\subsection{\texorpdfstring{$G= \Z_{p^a}\rtimes\Z_{p^b}$}{G=Zpa x Zpb}, \texorpdfstring{$p$}{p} odd}

It is a standard result from group cohomology \cite{brown1982cohomology} that
\begin{equation}
    \begin{aligned}
        \widetilde{\Omega}_0^\Spin(B\Z_{p^a}) &\simeq \widetilde{\Omega}_2^\Spin(B\Z_{p^a}) \simeq 0 \\
        \widetilde{\Omega}_1^\Spin(B\Z_{p^a}) &\simeq \widetilde{\Omega}_3^\Spin(B\Z_{p^a}) \simeq \Z_{p^a}
    \end{aligned}
\end{equation}
So the only non-zero contributions to $\widetilde{E}_{p,q}^2$ in total degree $p+q=3$ can come from $\widetilde{E}^2_{0,3}$ and $\widetilde{E}^2_{2,1}$.
Let us now compute them, by carefully taking into account the twist of the coefficients.

On $\widetilde{\Omega}_1^\Spin(B\Z_{p^a}) \simeq H_1(BN;\Z)$ the automorphism $x\rightarrow x^r$ induced by conjugation acts as multiplication by $r$.
\begin{equation}
    \begin{aligned}
        y: H_1(BN;\Z)&\longrightarrow H_1(BN;\Z)\\
            \alpha &\longmapsto r \cdot \alpha
    \end{aligned}
\end{equation}
while on $\widetilde{\Omega}_3^\Spin(B\Z_{p^a}) \simeq H_3(BN;\Z)$ it acts as multiplication by $r^2$
\begin{equation}
    \begin{aligned}
        y: H_3(BN;\Z)&\longrightarrow H_3(BN;\Z)\\
            \alpha &\longmapsto r^2 \cdot \alpha
    \end{aligned}
\end{equation}
Then we can compute $E^2_{0,3}$ as the coinvariants
\begin{equation}\label{eq:E03}
    E_{0,3}^2 \simeq \frac{\Z_{p^a}}{(r^2-1)\Z_{p^a}} \simeq \Z_{p^{a-c}}
\end{equation}
The last equality comes from the fact that $r^2-1 = p^{a-c}(p^{a-c}+2)$, and since $p$ is odd then $p^{a-c}+2$ is invertible in $\Z_{p^a}$.

The other contribution, $E_{2,1}^2$, requires computing homology with local coefficients of the infinite dimensional lens space $B\Z_n \simeq L^\infty_n$. We have done this in \hyperref[app:lens_space_localcoeffs]{Appendix A.2.1}, the result is 
\begin{equation}\label{eq:E21}
    E^2_{2,1} \simeq \frac{\text{ker}(\mathcal{N}(r))}{(r-1)\Z_{p^a}} \simeq \frac{p^{\text{max}(a-b,0)}\Z_{p^a}}{p^{a-c}\Z_{p^a}} \simeq \Z_{p^{\text{min}(a,b)-c}}
\end{equation}
where the norm $\mathcal{N}(r)$ is given by
\begin{equation}
    \mathcal{N}(r)=1+r+...+r^{p^b-1}
\end{equation}
Now that we have the $E^2$ page, there would be only two steps left to get the full bordism group: computing the differential \eqref{eq:differentials} and solving the extension problem. Rather than doing this explicitly, it is convenient to try and find bordism invariants on some candidate generators.

For the generator associated to $E^2_{0,3} \simeq \Omega_3^\Spin(BN)_{(H)}$, we use a three dimensional lens space $L^3_{p^a}$ with an $N$ holonomy of order $p^a$, and define a convenient $G$-representation.
This is a representation of dimension $d = p^c$ given by
\begin{equation}\label{eq:defrho0}
    \begin{aligned}
        \rho_0(x) &= \text{diag}(\zeta,\zeta^r,...,\zeta^{r^{d-1}}), \qquad \text{ for } \,\zeta = e^{2\pi i/p^a} \\
        \rho_0(y) &=
\begin{pmatrix}
0 & 1 & 0 & \cdots & 0 \\
0 & 0 & 1 & \cdots & 0 \\
\vdots & & & \ddots & \vdots \\
0 & 0 & 0 & \cdots & 1 \\
1 & 0 & 0 & \cdots & 0
\end{pmatrix},
    \end{aligned}
\end{equation}
where $\rho_0(y)$ is a cyclic permutation matrix. We then compute the reduced $\eta$-invariant of this representation on the lens space where a $\rho_0(x)$ holonomy is turned on.

This gives
\begin{equation}    \label{eq:etaNbord}
    \widetilde{\eta}(\rho_0,L^3_{p^a}[x]) = \frac{1}{2p^a}\sum_j r^j(p^a-r^j) = \frac{p^{a-c}-1}{2p^{a-c}} \quad \text{ mod 1} 
\end{equation}
which is of order $p^{a-c}$ since the numerator is even. This invariant generates the whole $\Z_{p^{a-c}}$ in \eqref{eq:E03}, which shows that the whole class survives in $\Omega_3^\Spin(BG)$ and therefore the differential $d_3$ is trivial.

Let us prove the second equality in \eqref{eq:etaNbord}, by splitting the sum in two. The first term is simply
\begin{equation}
    \frac{1}{2}\sum_{j=0}^{d-1} r^j = \frac{1}{2} \quad \text{ mod 1}
\end{equation}
since $r$ is even, so only the first summand contributes mod 1. The second is 
\begin{equation}
    \begin{aligned}
        \frac{1}{2p^a}\sum_{j=0}^{p^c-1} r^{2j} = \frac{1}{2p^a} \frac{r^{2p^c}-1}{r^2-1} = \frac{1}{2p^a}\sum_{k \geq 0} \binom{p^c}{k+1}(r^2-1)^k =\\= \frac{1}{2p^{a-c}} + \frac{1}{2p^a}\sum_{k \geq 1}   \binom{p^c}{k+1}(p^{a-c})^k(p^{a-c}+2)^k = \frac{1}{2p^{a-c}} \quad \text{ mod 1}
    \end{aligned}
\end{equation}
where the last equality holds because the numerator has enough factors of $p$ to cancel the denominator for $k\geq1$.

To solve the extension problem, we want to find an independent generator corresponding to the $E^2_{2,1}$ summand \eqref{eq:E21}. This is given by a lens space with holonomy $xy$. To show it is independent, we need a bordism invariant that vanishes on the other two generators coming from the two $\Z_n$ factors.

We use an $\eta$-invariant associated to a slightly more complicated virtual representation.
It is a $2d$-dimensional representation given as
\begin{equation}
    \rho_{V} = \rho_+ - \rho_-
\end{equation}
with
\begin{equation}
    \begin{aligned}
        \rho_+(x) = \begin{pmatrix}
            \rho_0(x) & 0 \\
            0 & \mathbbm{1}_d
            \end{pmatrix}, \qquad \rho_+(y) = \begin{pmatrix}
            \rho_1(y) & 0 \\
            0 & \rho_0(y)
            \end{pmatrix}\,, \\
            \rho_-(x) = \begin{pmatrix}
            \rho_0(x) & 0 \\
            0 & \mathbbm{1}_d
            \end{pmatrix}, \qquad \rho_-(y) = \begin{pmatrix}
            \rho_0(y) & 0 \\
            0 & \rho_1(y)
            \end{pmatrix}\,, 
    \end{aligned}
\end{equation}
where $\rho_0$ is defined as above in \eqref{eq:defrho0}, and
\begin{equation}
    \rho_1(y) = \begin{pmatrix}
0 & 1 & 0 & \cdots & 0 \\
0 & 0 & 1 & \cdots & 0 \\
\vdots & & & \ddots & \vdots \\
0 & 0 & 0 & \cdots & 1 \\
\lambda & 0 & 0 & \cdots & 0
\end{pmatrix}, \qquad \lambda = e^{2 \pi i/p^{b-c}}
\end{equation}
Computing the $\eta$-invariant for this representation exactly as above gives
\begin{equation}
    \begin{aligned}
        \eta(\rho_V,L^3_{p^a}[x]) = \eta(\rho_V,L^3_{p^b}[y]) &= 0 \\
        \eta(\rho_V,L^3_{p^{\text{max}(a,b)}}[xy]) &= \frac{1}{p^{\text{min}(a,b)-c}} \qquad \text{ mod 1}
    \end{aligned}
\end{equation}
which saturates the cyclic factor associated to \eqref{eq:E21} and shows that the extension problem is trivial.
From this we finally conclude that the full bordism group reads
\begin{equation}
    \Omega_3^\Spin(BG_{a,b,c}) \simeq \Z_{p^b} \oplus \Z_{p^{a-c}} \oplus \Z_{p^{\text{min}(a,b)-c}} \simeq \langle L^3_{p^b}[y], L^3_{p^{a}}[x], L^3_{p^{\text{max}(a,b)}}[xy] \,\rangle
\end{equation}

\subsection{\texorpdfstring{$G= \Z_{2^a}\rtimes\Z_{2^b}$}{G=Z2a x Z2b}}

Following the same steps as before, we start with the relevant reduced bordism groups \cite{Guo:2018vij,Grigoletto:2021zyv,Davighi:2022icj}:

\begin{equation}\label{eq:p=2bord}
    \begin{aligned}
        \widetilde{\Omega}_1^{\mathrm{Spin}}\!\left(B\mathbb{Z}_{2^a}\right)
        &\simeq \, \Z_{2^a}, \qquad\qquad
        \widetilde{\Omega}_2^{\mathrm{Spin}}\!\left(B\mathbb{Z}_{2^a}\right)
        \simeq \, \Z_{2} \\
        \widetilde{\Omega}_3^{\mathrm{Spin}}\!\left(B\mathbb{Z}_{2^a}\right)
        &\simeq
        \begin{cases}
        \mathbb{Z}_8, & a = 1, \\[4pt]
        \mathbb{Z}_{2^{a+1}} \oplus \mathbb{Z}_2, & a \geq 2.
        \end{cases}
    \end{aligned}
\end{equation}

In particular, for degree 3 we can explicitly describe generators. For $a=1$ the generator is a lens space $L_2^3\simeq\RP^3$.

For $a>1$, we can take as generators the two different lens spaces defined in the main text. 

To show that these two generate \eqref{eq:p=2bord} we compute $\eta$-invariants for two different representations.
We consider a complex Weyl fermion with charge 1 under $\Z_{2^a}$, and a real Majorana Weyl fermion with charge $2^{a-1}$. Call these representations $\rho_A$ and $\rho_B$ respectively. Their $\eta$-invariant on $L^3_{2^a}$ is a standard calculation and reads

\begin{equation}
    \begin{aligned}
         \widetilde{\eta}(\rho_A,L^3_{2^{a}}) = \frac{1-2^a}{2^{a+1}}, \qquad
         \widetilde{\eta}(\rho_B,L^3_{2^{a}}) = -\frac{2^a}{16}
    \end{aligned}
\end{equation}
This shows that $L^3_{2^a}$ generates the whole $\Z_{2^{a+1}}$ factor in \eqref{eq:p=2bord}. For $a\geq 2$, on the other lens space we use the formulae of e.g. Appendix C of \cite{Dierigl:2025rfn} to get
\begin{equation}
    \begin{aligned}
         \widetilde{\eta}(\rho_A,\widetilde{L}^3_{2^{a}}) = \frac{1-(-1)^a 2^a}{3\cdot2^{a+1}},\qquad 
         \widetilde{\eta}(\rho_B,\widetilde{L}^3_{2^{a}}) = -\frac{2^a+8(-1)^a}{48}
    \end{aligned}
\end{equation}
To isolate the $\Z_2$ factor in \eqref{eq:p=2bord} one takes a linear combination in bordism
\begin{equation}\label{eq:omegacombination2}
     \omega = [L^3_{2^{a}}] - 3 [\widetilde{L}^3_{2^{a}}]
\end{equation}
on which one can explicitly check that for all $a\geq2$
\begin{equation}
    \widetilde{\eta}(\rho_A,\omega) = 0, \qquad \widetilde{\eta}(\rho_B,\omega) = \frac{1}{2}
\end{equation}

To compute $E^2_{p,q}$ in the AHSS, we need the action of conjugation by $y$ on these generators. Reference \cite{Grigoletto:2021zyv} has the dual results in terms of bordism invariants, we express the same here in terms of the bordism generators directly. In degree 1, by definition conjugation by $y$ sends the $x$ holonomy on the circle to $x^r$, so the action in bordism is multiplication by $r$. In degree 2, since conjugation is an automorphism on bordism\footnote{This follows by functoriality of applying bordism, and that conjugating by $y$ always has the obvious inverse given by conjugating by $y^{-1}$.}, and it is not zero, the only option is that it acts as the identity.

In degree three, the action on $L_{2^a}^3$ is inherited from homology and is multiplication by $r^2$. On $\omega$ it acts trivially. This follows from the dual statement on $\eta$-invariants in \cite{Grigoletto:2021zyv}.

Taking coinvariants with respect to these actions gives the entries for the $E^2$ page which are shown in \hyperref[tab:two-primary-E2]{Table 2}.
\begin{table}[t]
\centering
\renewcommand{\arraystretch}{1.5}
\begin{tabular}{|c|c|c|c|}
\hline
Action $r$
  & $\widetilde E^2_{0,3}$
  & $\widetilde E^2_{1,2}$
  & $\widetilde E^2_{2,1}$ \\
\hline
$1+2^{a-c}$
  & $\mathbb Z_{2^{a-c+1}} \oplus \mathbb Z_2$
  & $\mathbb Z_2$
  & $\mathbb Z_{2^{\min(a,b)-c}}$ \\
\hline
$-1+2^{a-c}$
  & $\mathbb Z_{2^{a-c+1}} \oplus \mathbb Z_2$
  & $\mathbb Z_2$
  & $\begin{cases}
       0,           & b=c,\\
       \mathbb Z_2, & b>c
     \end{cases}$ \\
\hline
$1$
  & $\mathbb Z_{2^{a+1}} \oplus \mathbb Z_2$
  & $\mathbb Z_2$
  & $\mathbb Z_{2^{\min(a,b)}}$ \\
\hline
$-1$
  & $\mathbb Z_{2^{a+1}} \oplus \mathbb Z_2$
  & $\mathbb Z_2$
  & $\mathbb Z_2$ \\
\hline
\end{tabular}
\caption{Total-degree-three entries of the reduced $E^2$-page for
  $\mathbb Z_{2^a}\rtimes\mathbb Z_{2^b}$ with $yxy^{-1}=x^r$,
  $a\geq 2$, and $b\geq 1$. For $r=\pm 1+2^{a-c}$ we take
  $1\leq c\leq\min(a-2,b)$. We use $\mathbb Z_1=0$.}
\label{tab:two-primary-E2}
\end{table}

The $\widetilde{E}^2_{0,3}$ contribution survives to the $\infty$-page. To show it, we use modified representations that lift to the coinvariants, or equivalently, to full $G$ representations. To detect $\omega$, one can use a single Majorana fermion in the sign representation $\sigma$
\begin{equation}
    \sigma(x) = -1, \qquad \sigma(y)=1
\end{equation}
and compute its reduced $\eta$-invariant

\begin{equation}
    \widetilde{\eta}(\sigma,L_{2^{a}}^3) = -\frac{2^a}{16}, \qquad \widetilde{\eta}(\sigma,\omega) = \frac{1}{2}
\end{equation}

To detect the single lens space $L_{2^a}^3$, we can again use the representation $\rho_0$ defined in \eqref{eq:defrho0}, plugging in $p=2$. Then define another representation $\rho_y$ which has the same action for $y$, and a trivial action for $x$. The virtual representation obtained by the difference of the two has
\begin{equation}
    \eta(\rho_0-\rho_y,L_{2^a}^3) = \frac{1}{2} + \frac{1}{2^{a-c+1}}, \qquad \eta(\rho_0-\rho_y,\omega)=0
\end{equation}
showing that the full $\Z_{2^{a-c+1}}\oplus \Z_2$ survives.

The generator of $\widetilde{E}_{2,1}^2$ also survives all the way. One can take it to be a lens space with holonomy turned on for the element $xy$. To detect it, consider the characters
\begin{equation}
    \begin{aligned}
        \chi(x) &= e^{2 \pi i/m}, &\chi(y) &= 1, \qquad  \quad\text{ for }\,\,m=\text{gcd}(2^a,r-1) \\
        \psi(x) &= 1, &\psi(y) &= e^{2 \pi i/2^b},
    \end{aligned}
\end{equation}
and build the rank-zero virtual representation
\begin{equation}
    V = (\chi-\textbf{1})(\psi-\textbf{1}) = \chi \psi +\textbf{1}-\chi-\psi
\end{equation}
This representation, by construction, is zero when restricted to the subgroups $\langle x \rangle$ and $\langle y \rangle$, so if we find a generator for which the $\eta$-invariant of $V$ is not zero, it is necessarily independent.

Let $k$ be the order of $xy$ inside $G$, depending explicitly on $a,b,r$. The relevant $\eta$-invariant is
\begin{equation}
    \eta(V,L_{k}^3[xy]) = \frac{k}{m2^b}
\end{equation}

The results depending on $r$ are summarized in \hyperref[tab:two-primary-mixed-eta]{Table 3}. They precisely match the order of $\widetilde{E}^2_{2,1}$ as can be seen by comparing with \hyperref[tab:two-primary-E2]{Table 2}.

\begin{table}[t]
\centering
\renewcommand{\arraystretch}{1.5}
\begin{tabular}{|c|c|c|c|}
\hline
Action $r$
  & $k=\operatorname{ord}(xy)$
  & $m=\gcd(2^a,r-1)$
  & $\eta\!\left(V,L_k^3[xy]\right)\bmod 1$ \\
\hline
$1+2^{a-c}$
  & $2^{\max(a,b)}$
  & $2^{a-c}$
  & $\dfrac{1}{2^{\min(a,b)-c}}$ \\
\hline
$-1+2^{a-c}$, $b=c$
  & $2^{b+1}$
  & $2$
  & $0$ \\
\hline
$-1+2^{a-c}$, $b>c$
  & $2^b$
  & $2$
  & $\dfrac{1}{2}$ \\
\hline
$1$
  & $2^{\max(a,b)}$
  & $2^a$
  & $\dfrac{1}{2^{\min(a,b)}}$ \\
\hline
$-1$
  & $2^b$
  & $2$
  & $\dfrac{1}{2}$ \\
\hline
\end{tabular}
\caption{Reduced $\eta$-invariant of the virtual representation
  $V=(\chi-\mathbf{1})(\psi-\mathbf{1})$ on the lens space $L_k^3[xy]$
  with holonomy $xy$. In each case the invariant has exact order
  $|\widetilde E^2_{2,1}|$, as can be seen by comparing with \hyperref[tab:two-primary-E2]{Table 2}.}
\label{tab:two-primary-mixed-eta}
\end{table}

Finally, there is one more independent generator corresponding to the $\widetilde{E}^2_{1,2}$ component.

We will build it as a $T^2$ mapping torus, and show it cannot be realized as any combination of lens spaces.

To detect it, build the two sign characters
\begin{equation}
    \begin{aligned}
        \sigma_x(x) &= -1,& \quad \sigma_x(y)&=1 \\
        \sigma_y(x) &= 1, &\quad \sigma_y(y)&=-1
    \end{aligned}
\end{equation}
and the virtual rank-zero Majorana representation
\begin{equation}
    W = (\sigma_x-\textbf{1})(\sigma_y-\textbf{1})
\end{equation}
Its value on the mixed holonomy lens space is
\begin{equation}
    \eta(W,L_k^3[xy]) = \frac{k}{8}
\end{equation}
In order to detect an independent generator use the virtual Majorana representation
\begin{equation}\label{eq:virtual_delta}
    \Delta = W - \frac{m2^b}{8}V_\R
\end{equation}
This is well defined when
\begin{equation}\label{eq:divisibility_8m}
    8 \, |\, m \, 2^b
\end{equation}
By construction, $\Delta$ vanishes on all lens spaces considered so far. Let us compute it for a lens space with a general holonomy $x^iy^j$. Denote $k_{ij}$ the order of $x^iy^j$, and
\begin{equation}
    L_{ij} = L^3_{k_{ij}}[x^iy^j]
\end{equation}
the corresponding lens space. The usual $\eta$-invariant calculation for the virtual representation \eqref{eq:virtual_delta} gives
\begin{equation} \label{eq:last_detector}
    \eta(\Delta,L_{ij}) = \frac{k_{ij}}{8}(\epsilon_i\epsilon_j-ij) = 0 \quad \text{ mod 1}
\end{equation}
where $\epsilon_i = i $ mod 2 is the parity of $i$ and analogously for $\epsilon_j$. The vanishing modulo integers of \eqref{eq:last_detector} can be seen as follows. If $k_{ij}$ is a multiple of 4, \eqref{eq:last_detector} vanishes since the expression in brackets is even for all $i,j$. So assume $k_{ij}=2$ and $i,j\neq0$. From the presentation \eqref{eq:presentation_p2} we see that we need to set $j = 2^{b-1}$. Then one can explicitly check $x^iy^{2^{b-1}}$ is of order 2 only if $i = 2^{a-1}$. So there is only one case to check, for which
\begin{equation}
    \eta(\Delta,L_{ij}) \bigg{|}_{i=2^{a-1},j={2^{b-1}}} = -\frac{2^{a+b}}{16}
\end{equation}
For this to possibly be non-trivial, one needs $a+b\leq 3$. Together with satisfying \eqref{eq:divisibility_8m}, this only leaves $G = \Z_2 \times \Z_4$ as an option. But we know the abelian result from e.g. \cite{Guo:2018vij,Grigoletto:2021zyv}. For any non-trivial semidirect product satisfying \eqref{eq:divisibility_8m}, we showed that lens spaces cannot help find the last generator.

Of course we still need to show that the representation \eqref{eq:virtual_delta} is a good detector for the last generator. We build it as a $T^2$ bundle $M\rightarrow S^1$. As $G^\pm_{a,b,c}$ holonomies on the $T^2$ choose $(x,1)$ around the two non-trivial cycles, and a holonomy of $y$ on the base $S^1$. Take the geometric monodromy around the base circle to be
\begin{equation}\label{eq:monodromy}
    P = \begin{pmatrix}
        r & 2^a \\
        (rd-1)/2^a & d
    \end{pmatrix} \in SL(2;\Z)
\end{equation}
with $d$ any integer such that $rd-1=0$ mod $2^{a+1}$. Let $\alpha$ and $\beta$ be the cycles of the torus fiber, and $t$ the base circle. The fundamental group of a $T^2$ bundle with monodromy \eqref{eq:monodromy} satisfies by definition the relations
\begin{equation}
    t \alpha t^{-1} = \alpha^r \beta^{(rd-1)/2^a}, \qquad t \beta t^{-1} = \alpha^{2^a}\beta^{d}
\end{equation}
which with our choice of holonomies $(\alpha,\beta,t)\mapsto(x,1,y)$ give precisely
\begin{equation}
    yxy^{-1}=x^r, \qquad 1 = x^{2^a} 
\end{equation}
We now compute the $\eta$-invariant for the representation $W$, which we can view as a pulled back $(\Z_2\times \Z_2)$-valued representation. To do so, define the parity backgrounds $u,v\in H^1(M;\Z_2)$ by their value on the cycles as
\begin{equation}
    \begin{aligned}
        u(\alpha)&=1, \quad u(\beta)=u(t)=0, \\
        v(\alpha) &= v(\beta)=0, \quad v(t)=1.
    \end{aligned}
\end{equation}
and the corresponding real characters $\lambda_u,\lambda_v$.
We can rewrite the character $W$ as
\begin{equation}\label{eq:W_decomposition}
    W = \lambda_u(\lambda_v-1)-(\lambda_v-1)
\end{equation}

Note that $v$ is Poincaré dual to the torus fiber $T^2$. Given a 3-manifold $M$ with a spin structure labeled by $s\in H^1(M;\Z_2)$, and a $\Z_2$ background $a\in H^1(M;\Z_2)$ Poincaré dual to an oriented surface $PD(a)$, one can define the Arf-Brown-Kervaire invariant, see e.g.  \cite{Grigoletto:2021zyv,Christensen:2025ktc}
\begin{equation}
    \beta^{ABK}(a) = 4 \,\text{Arf}(PD(a),s)
\end{equation}
where we computed the Arf invariant of the quadratic refinement induced by the spin structure $s$ on the intersection form of $PD(a)$, see e.g. \cite{Hsieh:2020jpj,Grigoletto:2021zyv}.

From the discussion below (4.21) in \cite{Christensen:2025ktc} we know that we can use this invariant to compute $\eta$-invariants as
\begin{equation}
    \eta(\lambda_v-1,M) = \frac{1}{8}\beta^{ABK}(v)
\end{equation}

From \eqref{eq:W_decomposition} we see that we can interpret the action of $u$, seen as an element of $H^1(T^2;\Z_2)$, as shifting the spin structure as $s\mapsto s+u$, so combining all together we find
\begin{equation}
    \eta(W,M,s) = \frac{1}{2}\left( \text{Arf}(T^2,s+u)-\text{Arf}(T^2,s) \right)
\end{equation}
where we made the dependence on the spin structure explicit. Finally, we need to choose $s$, since the monodromy matrix \eqref{eq:monodromy} is the identity modulo 2, any choice of spin structure on the torus fiber extends to a spin structure of $M$. Then take a spin structure $s_{10} =(1,0)$ on the basis $(\alpha,\beta)$, and using that the Arf invariant on a $T^2$ is equal to $1$ on the fully periodic spin structure and $0$ otherwise, we finally find that 
\begin{equation}
    \eta(W,M,s_{10}) = \frac{1}{2}
\end{equation}
Finally, to prove independence from the other generators, we now show that
\begin{equation}
    \eta(V,M,s_{10})=0
\end{equation}
To do so, we use the APS index theorem to reduce to a perturbative calculation. On $M$, the representation $\psi$ gives holonomies
\begin{equation}
    \psi(\alpha) = \psi(\beta)= 1, \quad \psi(t) = e^{2\pi i/2^b}
\end{equation}
We define a continuous family of holonomies trivial on the fiber and given as
\begin{equation}
    \psi_z(t) = e^{2 \pi i z /2^b}
\end{equation}
Then clearly $\psi_0 = \textbf{1}$ and $\psi_1 = \psi$. Now consider the family of virtual representations
\begin{equation}
    V_z = (\chi-\textbf{1})(\psi_z-\textbf{1})
\end{equation}
and build a cylinder $X = M\times [0,1]$ with bundles $V_0$ and $V_1$ at the endpoints, interpolated smoothly by $V_z$. Note that the full bundle is not necessarily flat at intermediate points in the interval. By APS we have
\begin{equation}
    \eta(V_1,M)-\eta(V_0,M) = \int_X F_\chi \wedge F_{\psi}
\end{equation}
where we have written the only potentially non-vanishing term of the anomaly polynomial. But $F_\chi=0$ on the whole cylinder since $\chi$ is the pullback on $X$ of a fixed flat connection on $M$. So to compute the $\eta$-invariant of $V_1$ it is enough to compute it on $V_0$, but 
\begin{equation}
    V_0 = (\chi-\textbf{1})(\textbf{1}-\textbf{1}) = 0
\end{equation}
so its $\eta$-invariant vanishes. We finally conclude that 
\begin{equation}
    \eta(\Delta,M,s_{10}) = \eta(W,M,s_{10}) = \frac{1}{2} \neq 0
\end{equation}

The fact that this invariant vanishes on all lens spaces can be rephrased as the fact that $M$ is not in the image of (the pushforward of) any inclusion $\Z_k\hookrightarrow G$. It could, however, be obtained as the image of a bigger abelian group inside $G$. There always is one since $x^{2^{a-1}}$ is central so
\begin{equation}
    \langle x^{2^{a-1}},y \rangle \simeq \Z_2 \times \Z_{2^b}
\end{equation}
Let us show this is not the case. In fact, we can show that $M$ is not inherited from any proper subgroup $K \subset G$. Recall the two sign characters
\begin{equation}
    \sigma_x(x^iy^j) = (-1)^i, \qquad \sigma_y(x^iy^j) = (-1)^j
\end{equation}
Since $G$ has order a power of two, any proper subgroup $K$ has to lie inside some index 2 subgroup. By the Burnside basis theorem (see e.g. Theorem 5.3.2 of \cite{Robinson1996}) the only three index 2 subgroups of $G$ are
\begin{equation}
    \ker(\sigma_x), \quad \ker(\sigma_y), \quad \ker(\sigma_x \sigma_y)
\end{equation}
Now if $K\subseteq \ker(\sigma_x)$ or $K\subseteq \ker(\sigma_y)$ then the restriction of $W$ on it is trivially zero. If $K\subseteq \ker(\sigma_x \sigma_y)$ then $\sigma_x|_K = \sigma_y|_K$. Since $\sigma_x^2= \sigma^2_y=\textbf{1}$, we find
\begin{equation}
    W\big{|}_K = (\sigma_x-\textbf{1})^2\big{|}_K = -2(\sigma_x-\textbf{1})\big{|}_K  
\end{equation}
Therefore any bordism class $X_K$ inherited from $K$ must satisfy either $\eta(W,X_K)=0$ or
\begin{equation}
    \eta(W,X_K) = -2 \eta(\sigma_x-1,X_K)
\end{equation}
This cannot be the case for $M$, since $W$ gives a non-vanishing $\eta$-invariant, while $\eta(\sigma_x-\textbf{1},M)=0$ by construction.

\bibliographystyle{JHEP.bst}
\bibliography{asymm_anomalies}

\end{document}